\documentclass[sigconf, nonacm]{acmart}
\usepackage{mathtools}
\usepackage{bbm}
\usepackage{algorithm}
\usepackage[noend]{algpseudocode}
\usepackage{tikz}
\usetikzlibrary{arrows.meta}
\usepackage{subcaption}
\usetikzlibrary{arrows.meta,decorations.pathreplacing,plotmarks}
\definecolor{figorange}{RGB}{230,123,40}
\definecolor{figblue}{RGB}{35,105,190}
\definecolor{figgold}{RGB}{199,157,16}

\definecolor{figblue}{RGB}{0,90,181}
\definecolor{figorange}{RGB}{220,95,0}

\AtBeginDocument{%
  }

\DeclareMathOperator{\str}{STR}

\DeclareMathOperator{\sd}{sd}
\DeclareMathOperator{\subjto}{subject\ to}
\newcommand{\ennR}{\overline{\mathbb{R}}_{\geq 0}} 
\newcommand{\ennZ}{\overline{\mathbb{Z}}_{\geq 0}} 
\newcommand{\ones}{\mathbbm{1}}
\newcommand{\contd}{\qquad} 

\DeclarePairedDelimiter{\norm}{\lVert}{\rVert}
\DeclarePairedDelimiter{\abs}{\lvert}{\rvert}

\newtheorem{remark}{Remark}
\newtheorem{problem}{Problem}

\setcopyright{acmlicensed}
\copyrightyear{2026}
\acmYear{2027}
\acmDOI{XXXXXXX.XXXXXXX}
\acmConference[XXXX]{XXXX}{XXXX}{XXXX}
\acmISBN{978-1-4503-XXXX-X/2018/06}

\begin{document}

\title{Spatiotemporally Robust Motion Planning for STL Tasks using Mixed-Integer Linear Programming}

\author{Aron Karakai}
\email{akarakai@ethz.ch}
\orcid{0009-0000-7574-8783}
\correspondingauthor
\affiliation{%
  \institution{Automatic Control Laboratory, ETH Zurich}
  \city{Zurich}
  \country{Switzerland}
}

\author{Lars Lindemann}
\email{llindemann@ethz.ch}
\affiliation{%
  \institution{Automatic Control Laboratory, ETH Zurich}
  \city{Zurich}
  \country{Switzerland}
}


\begin{abstract}
  We study motion planning of cyber-physical systems that must satisfy time-critical specifications in the presence of uncertainties. In particular, we aim to increase robustness against disturbances arising simultaneously in space and time, for instance due to state estimation errors and communication delays. Spatiotemporal robustness (STR) was recently introduced to quantify the margins by which a trajectory can be perturbed jointly in space and time without violating a signal temporal logic (STL) specification. However, existing algorithms for STR, a multiobjective notion of robustness, are limited to monitoring and are not suitable for control synthesis. Here, we bridge this gap by encoding STR Pareto curves as mixed-integer linear programs (MILP). In this formulation, linear time-invariant dynamics can be imposed instead of a fixed signal, enabling motion planning with guaranteed or maximized robustness margins. We study the computational complexity of our encoding in theory via the induced number of binary variables and empirically via a set of simulations.
\end{abstract}




\maketitle

\section{Introduction}

Cyber-physical systems are becoming increasingly time-critical as they need to carry out complex tasks under stringent timing constraints. Consider, for example, a swarm of drones tasked with monitoring multiple wildfire sites under strict deadlines while avoiding collisions and remaining within communication range. At the same time, they may be subject to state estimation errors, as well as communication and computation delays. Their reliability therefore depends on their robustness, that is, their ability to meet their tasks even under uncertainties arising simultaneously in space and time.

To formally express  time-critical specifications, temporal logics, and in particular Signal Temporal Logic (STL) \cite{maler2004monitoring}, have emerged as a widely-used specification language  \cite{belta2019formal, lindemann2018control}. STL expresses specifications through a recursive structure in which predicates, atomic functions defined over the  trajectory of a system, are composed via Boolean and temporal operators. However, in its original formulation, STL satisfaction is a Boolean notion that does not quantify robustness. That is, knowing that a trajectory satisfies a specification does not reveal anything about how much, if at all, the trajectory can be perturbed in space or time without violating the specification.

Existing works on robust control \cite{bemporad2007robust,freeman2008robust} mitigate the effect of uncertainty, but focus solely on specifications that are not time-critical, such as stability. Spatial robustness for STL instead captures the maximum magnitude of a spatial disturbance that can be added to a trajectory without changing the satisfaction of a time-dependent specification \cite{fainekos_robustness_2009, donze_robust_2010}. However, computing spatial robustness is in general challenging. To account for this, spatial robust semantics were introduced in \cite{fainekos_robustness_2009} as a computationally efficient alternative that follow a recursive structure and soundly underapproximate spatial robustness.
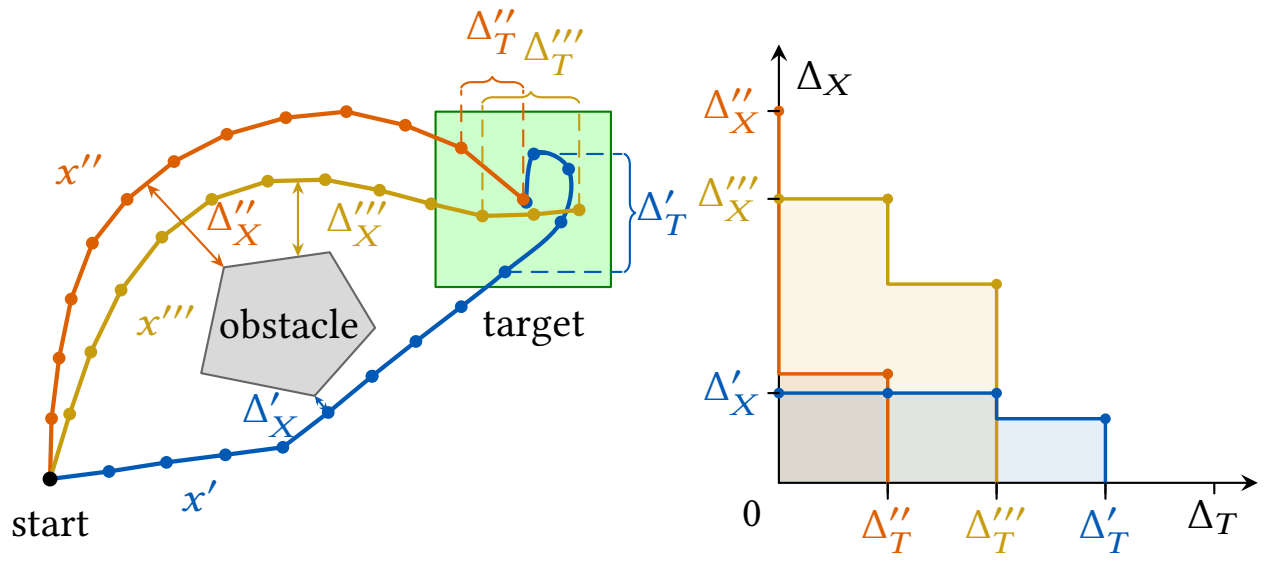
\begin{figure}[t]
    \centering
    \begin{subfigure}[b!]{0.46\columnwidth}
        \centering
\begin{tikzpicture}[scale=1, font=\small, line cap=round, line join=round,
                    dist/.style={<->, >={Stealth[length=2.6pt, width=2.2pt]}, thin}]
    \def\trajShort{(0.30,0.55) (0.69,0.60) (1.07,0.66) (1.46,0.71) (1.84,0.76) (2.14,0.99) (2.43,1.23)}
    \def\trajInTarget{(2.43,1.23) (2.72,1.46) (3.02,1.69) (3.31,1.92) (3.68,2.25) (3.73,2.60) (3.5,2.70) (3.45,2.38)}
    \def\trajLong{(0.30,0.55) (0.31,0.95) (0.36,1.35) (0.44,1.74) (0.58,2.11) (0.81,2.40) (1.12,2.65) (1.47,2.83) (1.86,2.94) (2.26,2.98) (2.65,2.89) (3.02,2.74) (3.43,2.40)}
    \def\trajBalanced{(0.30,0.55) (0.43,0.98) (0.57,1.39) (0.77,1.80) (1.04,2.15) (1.37,2.40) (1.74,2.52) (2.12,2.53) (2.48,2.46) (2.82,2.37) (3.16,2.29) (3.50,2.30) (3.80,2.33)}

    \filldraw[fill=black!15, draw=black!60] (1.30,1.25) -- (2.05,1.10) -- (2.45,1.55) -- (2.15,2.05) -- (1.45,1.95) -- cycle;
    \node at (1.88,1.58) {obstacle};
    \filldraw[fill=green!20, draw=green!50!black] (2.85,1.82) rectangle (4.01,2.98);
    \node[anchor=north] at (3.50,1.77) {target};

    \draw[figblue, thick, mark=*, mark size=0.8pt] plot coordinates {\trajShort};
    \draw[figblue, thick, mark=*, mark size=0.8pt] plot[smooth, tension=0.65] coordinates {\trajInTarget};
    \draw[figorange, thick, mark=*, mark size=0.8pt] plot coordinates {\trajLong};
    \draw[figgold, thick, mark=*, mark size=0.8pt] plot coordinates {\trajBalanced};
    \node[figorange, anchor=east] at (0.78,2.6) {$x''$};
    \node[figblue, anchor=north] at (1.3,0.65) {$x'$};
    \node[figgold, anchor=west] at (0.76,1.6) {$x'''$};

    \draw[dist, figblue, >={Stealth[length=1.8pt, width=1.6pt]}] (2.05,1.10) -- (2.14,0.99)
        node[at end, anchor=north west, inner sep=1.5pt, xshift=-18pt, yshift=5.5pt] {$\Delta_X'$};
    \draw[dist, figorange] (1.45,1.95) -- (0.94,2.50) node[near start, anchor=south west, inner sep=0pt] {$\Delta_X''$};
    \draw[dist, figgold] (1.94,2.02) -- (1.94,2.525)
        node[midway, anchor=west, inner sep=2pt, xshift=3pt, yshift=-1pt] {$\Delta_X'''$};

    \draw[figblue, thin, densely dashed]
        (3.31,1.92) -- (4.08,1.92);
    \draw[figblue, thin, densely dashed]
        (3.5,2.70) -- (4.08,2.70);
    \draw[figblue, thin, decorate,
          decoration={brace, amplitude=2pt}]
        (4.10,2.70) -- (4.10,1.92)
        node[midway, right=-1pt] {$\Delta_T'$};

    \draw[figorange, thin, densely dashed]
        (3.02,2.74) -- (3.02,3.12);
    \draw[figorange, thin, densely dashed]
        (3.43,2.40) -- (3.43,3.12);
    \draw[figorange, thin, decorate,
          decoration={brace, amplitude=2pt}]
        (3.02,3.14) -- (3.43,3.14)
        node[midway, above=3pt] {$\Delta_T''$};

    \draw[figgold, thin, densely dashed]
        (3.16,2.29) -- (3.16,3.02);
    \draw[figgold, thin, densely dashed]
        (3.80,2.33) -- (3.80,3.02);
    \draw[figgold, thin, decorate,
          decoration={brace, amplitude=2pt}]
        (3.16,3.04) -- (3.80,3.04)
        node[pos=0.75, above=2pt] {$\Delta_T'''$};

    \fill (0.30,0.55) circle (1.4pt);
    \node[anchor=north] at (0.30,0.45) {start};
\end{tikzpicture}
    \end{subfigure}
    \hfill
    \begin{subfigure}[b!]{0.46\columnwidth}
        \centering
\begin{tikzpicture}[scale=1, font=\small, x=0.72cm, y=4.24cm, line cap=round, line join=round]
    \fill[figorange, fill opacity=0.1] (0,0) -- (0,0.58) -- (0,0.17) -- (1,0.17) -- (1,0) -- cycle;
    \fill[figgold, fill opacity=0.1] (0,0) -- (0,0.443) -- (1,0.443) -- (1,0.31) -- (2,0.31) -- (2,0) -- cycle;
    \fill[figblue, fill opacity=0.1] (0,0) -- (0,0.14) -- (1,0.14) -- (2,0.14) -- (2,0.1) -- (3,0.1) -- (3,0) -- cycle;
    \draw[-stealth] (0,0) -- (4.4,0) node[below left] {$\Delta_T$};
    \draw[-stealth] (0,0) -- (0,0.684) node[below right] {$\Delta_X$};
    \foreach \k in {1,...,4} \draw (\k,0) -- ++(0,-2pt);
    \node[below left] at (0,0) {$0$};
    \draw[figorange, line width=0.65pt] (0,0.58) -- (0,0.17) -- (1,0.17) -- (1,0);
    \draw[figgold, line width=0.65pt] (0,0.443) -- (1,0.443) -- (1,0.31) -- (2,0.31) -- (2,0);
    \draw[figblue, line width=0.65pt] (0,0.14) -- (1,0.14) -- (2,0.14) -- (2,0.1) -- (3,0.1) -- (3,0);
    \foreach \t/\x in {0/0.58, 1/0.17} \fill[figorange] (\t,\x) circle (1pt);
    \foreach \t/\x in {0/0.443, 1/0.443, 2/0.31} \fill[figgold] (\t,\x) circle (1pt);
    \foreach \t/\x in {0/0.14, 1/0.14, 2/0.14, 3/0.1} \fill[figblue] (\t,\x) circle (1pt);
    \draw (0,0.58) -- ++(-2pt,0) node[figorange, left, inner sep=1pt] {$\Delta_X''$};
    \draw (1,0) -- ++(0,-3pt) node[figorange, below, inner sep=1.5pt] {$\Delta_T''$};
    \draw (0,0.443) -- ++(-2pt,0) node[figgold, left, inner sep=1pt] {$\Delta_X'''$};
    \draw (2,0) -- ++(0,-3pt) node[figgold, below, inner sep=1.5pt] {$\Delta_T'''$};
    \draw (0,0.14) -- ++(-2pt,0) node[figblue, left, inner sep=1pt] {$\Delta_X'$};
    \draw (3,0) -- ++(0,-3pt) node[figblue, below, inner sep=1.5pt] {$\Delta_T'$};
\end{tikzpicture}
    \end{subfigure}
    \caption{Spatial and temporal robustness as competing objectives. (Left) The blue trajectory $x'$ reaches the target the earliest and is thus the most temporally robust ($\Delta_T'>\Delta_T''$), whereas the red trajectory $x''$ keeps the largest distance from the obstacle and is thus the most spatially robust ($\Delta_X''>\Delta_X'$). The orange trajectory $x'''$ navigates this trade-off and is the most spatiotemporally robust ($\Delta_X'''>\Delta_X'$ and $\Delta_T'''>\Delta_T''$). (Right) Spatiotemporal robustness $\str^\varphi(x)$ capturing joint spatial and temporal uncertainties via Pareto fronts. This ensures that, for each spatiotemporal uncertainty $(\Delta_X, \Delta_T)  \preccurlyeq \str^\varphi(x)$, the trajectory $x(t-\Delta_T)+\Delta_X$ satisfies the task\protect\footnotemark.}
    \label{fig:tradeoff}
\end{figure}
\footnotetext{Note: we deliberately simplified the notation for this example.}
Separately, timing uncertainties have been studied to handle deadline misses \cite{bernat2001weakly}, including those in control loops \cite{maggio2020control,sinnema2025analysis}. In the context of temporal logics, \cite{alur1996punctuality} introduces specification-level tolerance to timing imprecision, while \cite{chen2022stl} investigates a system's ability to recover from violating specifications. These notions are different from temporal robustness for STL \cite{donze_robust_2010}, which captures the maximum magnitude of a temporal disturbance that can act on a trajectory without changing the satisfaction of the  specification.

The need for capturing spatial and temporal uncertainties jointly is crucial in time-critical systems. However, robustifying against them separately can lead to competing objectives, e.g., consider the task of reaching a target within a deadline while avoiding an obstacle, as illustrated in Figure~\ref{fig:tradeoff} (left). Taking the shortest path maximizes temporal robustness, but can result in small spatial robustness margins against hitting the obstacle. Spatiotemporal robustness (STR) was introduced in \cite{schon_spatiotemporal_2026} to navigate these trade-offs between spatial and temporal robustness. Instead of optimizing for scalar metrics (denoted by $\Delta_X$ and $\Delta_T$ in Figure~\ref{fig:tradeoff}), STR is an inherently multiobjective notion of robustness that captures the effect of joint spatial and temporal uncertainties via Pareto fronts, see Figure~\ref{fig:tradeoff} (right). In a similar fashion as for spatial robustness, \cite{schon_spatiotemporal_2026} proposed computationally efficient robust semantics that underapproximate the STR of a trajectory.

While \cite{schon_spatiotemporal_2026} provided algorithms for monitoring the STR of a system trajectory, these are not suitable for motion planning. For spatial robustness, this gap has been closed by encoding the robust semantics as a mixed-integer linear program (MILP) \cite{raman_model_2014, farahani2015robust, kurtz_mixed-integer_2022}. This turns the computation of the robust semantics into a principled optimization problem, in which the system trajectory need not be fixed, but can be a decision variable instead, alongside the input sequence, subject to linear dynamics constraints. Similar MILP approaches have been proposed for temporal robustness as well \cite{rodionova_time-robust_2021, le2024time}. However, it is unclear how such MILP encodings can be derived for spatiotemporal robustness as, unlike spatial and temporal robustness, spatiotemporal robustness is not a scalar number.

In this paper, we address this issue and develop a MILP encoding for the robust semantics of STR. To that end, we build on similar tools as those used for spatial and temporal robustness, but we bring them to the multiobjective setting of STR. The resulting set of MILP constraints can be readily extended with the dynamics of a discrete-time linear time-invariant (LTI) system, allowing us to synthesize state and input sequences with maximal spatiotemporal robustness or, alternatively, with a guaranteed lower bound on STR.

\subsection*{Contributions and Outline}
We develop a MILP encoding for the  robust semantics of STR that enables spatiotemporally robust motion planning for STL tasks. In particular, we make the following contributions:
\begin{enumerate}
    \item we formulate the spatiotemporally robust motion planning problem in which we aim to maximize, or lower bound, the STR of an LTI system with respect to an STL task,
    \item we propose a recursive algorithm to construct a set of MILP constraints that encode the Pareto sets of the STR robust semantics, and
    \item we build on the MILP encoding to synthesize state and input trajectories that solve the spatiotemporally robust motion planning problem.
\end{enumerate}

To that end, we review the necessary background in Section~\ref{sec:preliminaries}, formulate the planning problem in Section~\ref{sec:problem}, present the MILP encoding in Sections~\ref{sec:MILP-predicates} and \ref{sec:MILP-naive}, and prove its exactness in Section~\ref{sec:encoding-exactness}. Moreover, since MILPs scale poorly with the number of binary variables, we propose a modified encoding with drastically fewer binary variables in Section~\ref{sec:relaxation}, and a complexity analysis of both encodings in Section~\ref{sec:complexity}. In Section~\ref{sec:dynamics}, we assemble the optimization problem for spatiotemporally robust motion planning. Finally, in Section~\ref{sec:simulation}, we demonstrate our method on a drone delivery task.

\subsection*{Notation}
We denote by $\overline{\mathbb{R}} := \mathbb{R}\cup\{-\infty, \infty\}$ and $\overline{\mathbb{Z}} := \mathbb{Z}\cup\{-\infty, \infty\}$ the extended reals and integers, respectively, and $\ennR$ and $\ennZ$ stand for their nonnegative counterparts. For $a, b\in\mathbb{Z}$, we write $[a;b] := \{k\in\mathbb{Z}\mid a\leq k\leq b\}$ for the set of integers between $a$ and $b$. The Minkowski sum of two sets $A, B\subseteq\mathbb{R}^n$ is $A\oplus B := \{a + b\mid a\in A,\, b\in B\}$, and we abbreviate $a\oplus B := \{a\}\oplus B$ for $a\in\mathbb{R}^n$. Moreover, $\ones_n\in\mathbb{R}^n$ denotes the vector of ones. 
For a set $S$, $\partial S$ denotes its boundary, $\abs{S}$ its cardinality, and $2^S$ its power set. Finally, $\top$ and $\bot$ stand for logical true and false, respectively. We use $\norm{\cdot}_p$ and $\abs{\cdot}_p$ for signal and vector $p$-norms, respectively, and drop $p$ for the Euclidean norm $\abs{\cdot}$.

\section{Preliminaries}\label{sec:preliminaries}
We first present our notation for signals as well as spatial and temporal perturbations acting on them. We then recall signal temporal logic (STL) as our specification language and the concept of spatiotemporal robustness (STR) introduced in \cite{schon_spatiotemporal_2026}. Finally, we review the robust semantics of STR, which provide an efficient underapproximation and form the basis of our MILP encoding.

\subsection{Signals and Perturbations}
In this paper, we consider discrete-time signals taking values in $\mathbb{R}^n$ for some $n\geq1$. We denote the space of such signals by
\begin{equation}
    \mathcal{S} := (\mathbb{R}^n)^{\mathbb{Z}} = \{x:\mathbb{Z} \to \mathbb{R}^n\}.
\end{equation}

Depending on the setting of the following sections, we assume either that a signal $x\in \mathcal{S}$ is given or that it is generated by known linear time-invariant (LTI) dynamics of the form
\begin{equation}\label{eq:LTI-dyn}
    x(t+1) = Ax(t) + Bu(t),
\end{equation}
where $A\in\mathbb{R}^{n\times n}$, $B\in\mathbb{R}^{n\times n_u}$, and $u:\mathbb{Z}\to \mathbb{R}^{n_u}$ is a control signal. In both cases, we are interested in the effects of spatial and temporal perturbations on these signals. Firstly, a signal $x\in \mathcal{S}$ may be perturbed in its state  by an additive disturbance signal $\delta_X\in \mathcal{S}$. Secondly, disturbances can also arise in time. For this case, we introduce an asynchronous shift operator $\sigma:\mathcal{S}\times\mathbb{Z}^n\to\mathcal{S}$ by
\begin{equation}
    \sigma(x, \delta_T)(t) := \begin{bmatrix}
        x_1(t-\delta_{T, 1})  \\ \vdots \\ x_n(t-\delta_{T, n})
    \end{bmatrix}
\end{equation}
for a temporal perturbation $\delta_T=[\delta_{T,1} \hspace{0.6em} \cdots \hspace{0.6em} \delta_{T,n}]^\top \in \mathbb{Z}^n$. Finally, as the main focus of this paper, a signal may be affected by joint spatial and temporal perturbations, leading to the perturbed signal
\begin{equation}\label{eq:spatiotemporal-perturbation}
    \sigma(x, \delta_T)(t) + \delta_X(t), \quad t\in \mathbb{Z},
\end{equation}
for some $\delta_X\in\mathcal{S}$ and $\delta_T\in\mathbb{Z}^n$, in place of the nominal signal $x(t)$.

\subsection{Signal Temporal Logic}
Spatiotemporal robustness quantifies robustness margins with respect to a given specification that is defined over a signal, e.g.,  the trajectories of the system at hand. While, in principle, STR can be defined for more general specifications, we consider specifications expressed in signal temporal logic (STL) \cite{maler2004monitoring}, similar to \cite{schon_spatiotemporal_2026}.

STL has a recursive structure where the leaves are called predicates. A predicate $\mu:\mathbb{R}^n\to \{0,1\}$ evaluates whether a point in the state space is a member of an associated set $O^\mu \subseteq \mathbb{R}^n$. That is,
\begin{equation}\label{eq:predicate}
    \mu(z) := \begin{cases}
        \top &\textrm{if} \hspace{0.5em} z\in O^\mu,\\
        \bot &\textrm{otherwise},
    \end{cases}
\end{equation}
where $O^\mu$ is conventionally defined as the zero-superlevel set of a predicate function. In this paper, we restrict our attention to predicates corresponding to polyhedra in the state space. Formally, this means that for any predicate $\mu$, we have
\begin{equation}\label{eq:polytope-O}
    O^\mu = \{z\in \mathbb{R}^n \mid G z \leq h\}
\end{equation}
for some matrix $G\in\mathbb{R}^{m\times n}$ and vector $h\in\mathbb{R}^m$, where $m\geq 1$ is the number of faces of $O^\mu$. Let $g_1^\top, g_2^\top, \dots, g_m^\top$ denote the rows of $G$ and assume, without loss of generality, that each of them has unit norm.

The syntax of STL is then given by
\begin{equation}\label{eq:STL-syntax}
    \varphi ::= \top \mid \mu \mid \varphi' \land \varphi'' \mid \varphi' \lor \varphi'' \mid \mathbf{G}_I \varphi' \mid \mathbf{F}_I \varphi' \mid \varphi' \mathbf{U}_I \varphi'',
\end{equation}
where $\varphi'$ and $\varphi''$ are STL formulae themselves, $I\subseteq \mathbb{Z}$ is an interval, and $\land$, $\lor$, $\mathbf{G}_I$, $\mathbf{F}_I$, and $\mathbf{U}_I$ stand for the conjunction, disjunction, always, eventually, and until operators, respectively. The corresponding semantics $(x, t)\models \varphi$, which denote that a signal $x$ satisfies the formula $\varphi$ at time $t$, are defined as follows.

\begin{definition}[Qualitative STL semantics]\label{def:STL-semantics}
    Let $x\in\mathcal{S}$ be a signal, $t \geq 0$ a time, and $\varphi$ an STL formula. Then, the semantics of $\varphi$ are defined as
    \begin{align*}
        &(x, t) \models \top && \textrm{by definition},\\
        &(x, t) \models \mu && \textrm{if}\hspace{0.5em} x(t)\in O^\mu,\\
        &(x, t) \models \varphi' \land \varphi'' && \textrm{if}\hspace{0.5em} (x, t) \models \varphi' \hspace{0.5em} \textrm{and} \hspace{0.5em} (x, t) \models \varphi'',\\
        &(x, t) \models \varphi' \lor \varphi'' && \textrm{if}\hspace{0.5em} (x, t) \models \varphi' \hspace{0.5em} \textrm{or} \hspace{0.5em} (x, t) \models \varphi'',\\
        &(x, t) \models \mathbf{G}_I\varphi' && \textrm{if}\hspace{0.5em} (x, \tau) \models \varphi' \hspace{0.5em} \forall \tau\in t\oplus I,\\
        &(x, t) \models \mathbf{F}_I\varphi' && \textrm{if}\hspace{0.5em} \exists \tau\in t\oplus I \hspace{0.5em} \textrm{s.t.} \hspace{0.5em} (x, \tau) \models \varphi',\\
        &(x, t) \models \varphi' \mathbf{U}_I \varphi'' && \textrm{if}\hspace{0.5em} \exists \tau\in t\oplus I \hspace{0.5em} \textrm{s.t.} \hspace{0.5em} (x, \tau) \models \varphi'' \\
        & && \contd \textrm{and} \hspace{0.5em} (x, \tau') \models \varphi' \hspace{0.5em} \forall \tau'\in [t; \tau].
    \end{align*}
\end{definition}

The horizon of a formula $\varphi$, which we denote by $H_\varphi$, is a time horizon such that knowledge of $x(0),\hdots,x(H_\varphi)$ is sufficient to determine $(x,0)\models \varphi$, see \cite{dokhanchi2014line} for a formal definition. For example, the horizon of $\varphi:=\mathbf{F}_{[10; 20]}\mathbf{G}_{[5;15]}\mu$, for any predicate $\mu$, is $H_\varphi=35$.

\begin{remark}
    We consider STL in positive normal form, i.e., without the negation operator, since spatiotemporal robustness is not yet defined for negations \cite{schon_spatiotemporal_2026}. This is without loss of generality as every formula can be written in positive normal form by pushing down negations to the predicates and taking the complements of the sets $O^\mu$, see \cite{sadraddini2015robust} for details. This rewriting alters semantics only on their boundaries, which is immaterial in our setting.
\end{remark}

The semantics of STL allow us to formally reason about the satisfaction of rich specifications. In real-world applications, however, it is desirable to satisfy such specifications with some quantifiable margin of robustness instead of in a Boolean sense. This idea prompted the development of various notions of robustness.

\subsection{Spatiotemporal Robustness}

Classical notions of robustness quantify disturbances on the state \cite{fainekos_robustness_2009} or along the time axis \cite{donze_robust_2010, lindemann_temporal_2022, rodionova_time-robust_2021} under which a specification remains satisfied. By contrast, spatiotemporal robustness \cite{schon_spatiotemporal_2026} considers both simultaneously and aims to quantify the margins by which a signal can be perturbed jointly in space and time, as shown in equation \eqref{eq:spatiotemporal-perturbation}, without violating the specification.

Accordingly, its definition is based on an admissible set of perturbations that captures both of these axes. Namely, for a given signal $x\in\mathcal{S}$, time $t \geq 0$, and STL formula $\varphi$, we consider
\begin{multline}\label{eq:D-phi}
    D^\varphi(x, t) := \{(\Delta_X, \Delta_T)\in \ennR \times\ennZ \mid (\sigma(x, \delta_T) + \delta_X, t) \models \varphi \\ \forall \delta_X\in \mathcal{S} \hspace{0.5em} \textrm{s.t.} \hspace{0.5em} \norm{\delta_X}_\infty\leq\Delta_X \hspace{0.5em} \textrm{and} \hspace{0.5em} \forall \delta_T\in[-\Delta_T; \Delta_T]^n\},
\end{multline}
where $\norm{\cdot}_\infty$ is the signal $\infty$-norm, defined over the Euclidean norm $\abs{\cdot}$ on $\mathbb{R}^n$. That is, assuming $(x, t)\models \varphi$, $D^\varphi(x,t)$ is the set of norm-bounds on spatiotemporal perturbations that preserve the satisfaction of $\varphi$. Intuitively, spatiotemporal robustness is then the maximum of these norm-bounds.

However, STR is an inherently multiobjective notion, as there is no total order on $D^\varphi(x, t)$. Instead, we equip $D^\varphi(x, t)$ with the product partial order on $\Omega := \ennR \times \ennZ$, so that $(\Delta_X, \Delta_T) \succcurlyeq (\Delta_X', \Delta_T')$ if and only if $\Delta_X \geq \Delta_X'$ and $\Delta_T \geq \Delta_T'$. In addition, $(\Delta_X, \Delta_T) \succ (\Delta_X', \Delta_T')$ if and only if $(\Delta_X, \Delta_T) \succcurlyeq (\Delta_X', \Delta_T')$ and $(\Delta_X, \Delta_T) \neq (\Delta_X', \Delta_T')$. This partial order allows us to take the Pareto maximum over all admissible perturbations. In particular, for $D \subseteq \Omega$, the set of maximal elements of $D$ is defined as
\begin{equation}\label{eq:pareto-max}
    \max D := \{\xi\in D \mid \nexists \eta \in D \hspace{0.5em} \textrm{s.t.} \hspace{0.5em} \eta \succ \xi \}.
\end{equation}
The Pareto maximum \eqref{eq:pareto-max} allows us to define spatiotemporal robustness, following the definition from \cite{schon_spatiotemporal_2026}.

\begin{definition}[Spatiotemporal robustness]\label{def:STR}
    Let $x\in\mathcal{S}$ be a signal, $t \geq 0$ a time, and $\varphi$ an STL formula. Then, the spatiotemporal robustness of $x$ with respect to $\varphi$ at time $t$ is defined as
    \begin{equation*}
        \str^\varphi(x,t):=\max D^\varphi (x, t),
    \end{equation*}
    where the maximum is taken in the product partial order.
\end{definition}

By definition, if $x$ satisfies $\varphi$ at time $t$, then the spatiotemporally perturbed signal $\sigma(x, \delta_T) + \delta_X$ also satisfies $\varphi$ at time $t$ whenever $(\norm{\delta_X}_\infty, \abs{\delta_T}_\infty)  \preccurlyeq (\Delta_X, \Delta_T)$ for some $(\Delta_X, \Delta_T) \in \str^\varphi(x,t)$.

\subsection{Robust Semantics for STR}

Computing $\str^\varphi(x,t)$ directly from Definition~\ref{def:STR} is intractable in general. Instead, we rely on the \emph{robust semantics} for STR from \cite{schon_spatiotemporal_2026}. Like their spatial \cite{fainekos_robustness_2009} and temporal \cite{donze_robust_2010} counterparts, these provide a quantitative alternative to the qualitative semantics of Definition~\ref{def:STL-semantics}, keeping the recursive structure, to efficiently underapproximate the spatiotemporal robustness.

In particular, the STR robust semantics of a formula $\varphi$ compute spatiotemporal robustness as in Definition~\ref{def:STR} only for the predicates of $\varphi$ and then propagate these Pareto curves through the structure of $\varphi$, taking recursive minima and maxima. To formalize this idea, we now define the minimum and maximum over subsets $D^1$ and $D^2$ of $\Omega$ as
\begin{subequations}\label{eq:po-extrema}
    \begin{align}
        \min\{D^1,\, D^2\} &:= \max\left(D^1_\downarrow\cap D^2_\downarrow\right),\\
        \max\{D^1,\, D^2\} &:= \max\left(D^1\cup D^2\right),
    \end{align}
\end{subequations}
respectively, where $D_\downarrow$ is the downward closure of $D$, defined as
\begin{equation}
    D_\downarrow := \{\xi\in\Omega \mid \exists\, \eta\in D: \eta\succcurlyeq\xi\}.
\end{equation}
That is, the downward closure of a set $D$ is the set of all points dominated by some element of $D$. Extrema over more than two sets are defined inductively. With this in hand, the robust semantics for STR are defined as follows \cite{schon_spatiotemporal_2026}.

\begin{definition}[Spatiotemporal robust STL semantics]\label{def:STR-semantics}
    Let $x\in\mathcal{S}$ be a signal, $t \geq 0$ a time, and $\varphi$ an STL formula  with syntax \eqref{eq:STL-syntax}. Then, the spatiotemporal robust STL semantics are denoted by $\rho^\varphi (x, t) \subseteq \ennR \times \ennZ$ and defined as
    \begin{align*}
        \rho^{\top}(x,t) &= \left\{ (\infty, \infty) \right\}, \\
        \rho^{\mu}(x,t) &= \str^{\mu}(x,t), \\
        \rho^{\varphi' \land \varphi''}(x,t) &= \min\left\{ \rho^{\varphi'}(x,t),\, \rho^{\varphi''}(x,t) \right\}, \\
        \rho^{\varphi' \lor \varphi''}(x,t) &= \max\left\{ \rho^{\varphi'}(x,t),\, \rho^{\varphi''}(x,t) \right\}, \\
        \rho^{\mathbf{G}_I \varphi'}(x,t) &= \min_{\tau \in t \oplus I} \rho^{\varphi'}(x,\tau), \\
        \rho^{\mathbf{F}_I \varphi'}(x,t) &= \max_{\tau \in t \oplus I} \rho^{\varphi'}(x,\tau), \\
        \rho^{\varphi' \mathbf{U}_I \varphi''}(x,t) &= \max_{\tau \in t \oplus I} \min\left\{ \rho^{\varphi''}(x,\tau),\, \min_{\tau' \in [t;\tau]} \rho^{\varphi'}(x,\tau') \right\}.
    \end{align*}
\end{definition}

Crucially, $\rho^\varphi(x,t)$ returns a nonempty robustness margin only if $(x,t)\models \varphi$. Formally, we have that
\begin{equation}
    \rho^\varphi(x,t) \neq \emptyset \quad \implies \quad (x,t)\models \varphi
\end{equation}
holds for any signal $x\in\mathcal{S}$, time $t \geq 0$, and STL formula $\varphi$. Equally important, $\rho^\varphi(x,t)$ underapproximates $\str^\varphi(x,t)$. That is, for any $(\Delta_X, \Delta_T)\in \rho^\varphi(x,t)$, there exists $(\Delta_X', \Delta_T')\in \str^\varphi(x,t)$ such that $(\Delta_X, \Delta_T)\preccurlyeq(\Delta_X', \Delta_T')$; see \cite[Theorem~1]{schon_spatiotemporal_2026}.

\section{Spatiotemporally Robust Motion Planning}\label{sec:problem}

Algorithms for computing the spatiotemporal robustness of a given signal through the robust semantics of Definition~\ref{def:STR-semantics} are presented in \cite{schon_spatiotemporal_2026}. These treat the signal as a fixed input and are therefore suited for monitoring, but not for control synthesis. In this paper, we aim to develop tools for the synthesis of control sequences that lower bound or even maximize spatiotemporal robustness.

To that end, we parametrize STR Pareto fronts as functional envelopes over the $\Delta_T$-axis. That is, we define
\begin{equation}
    \rho^\varphi (x,t)(\Delta_T) := \max\{\Delta_X\in\ennR \mid (\Delta_X, \Delta_T)\in \rho^\varphi(x,t)_\downarrow\},
\end{equation}
whenever the right-hand side is nonempty. Conversely, we let $\rho^\varphi (x,t)(\Delta_T):=-\infty$ to indicate that no $\Delta_X\in\ennR$ exists such that $(\Delta_X, \Delta_T)\in \rho^\varphi(x,t)_\downarrow$. This functional representation allows us to compute $\rho^\varphi (x,t)(\Delta_T)$ through scalar minima and maxima for each $\Delta_T$ instead of relying on the set-valued extrema used in Definition \ref{def:STR-semantics}. Consequently, this representation can be more easily absorbed in an optimization algorithm. The equivalence of computing the robust semantics in either representation is proven later in Section~\ref{sec:encoding-exactness}.

Irrespective of the representation, the value of $\rho^\varphi (x,t)$ is a Pareto set. Hence, in order to maximize it during controller synthesis, we consider a scalarization through an appropriate choice of trade-off between the spatial and temporal axes. Since choosing the most useful trade-off depends on the given application, we formulate the motion planning problem in terms of a general scalarization function $f:2^\Omega \to \mathbb{R}$ with the monotonicity property
\begin{equation}
    D^1_\downarrow \subseteq D^2_\downarrow \subseteq \Omega \quad \implies \quad f(D^1) \leq f(D^2),
\end{equation}
so that dominance in STR translates to higher values of the scalar robustness metric $f$. We associate with $f$ a constant $\varepsilon\in\mathbb{R}$, denoting a desired lower bound on $f(\rho^\varphi(x,0))$, that we choose  such that
\begin{equation}\label{eq:scalar_implication}
    f(\rho^\varphi(x,0)) \geq \varepsilon \implies (x, 0) \models \varphi,
\end{equation}
and that we may select to guarantee a desired robustness margin. 

In this paper, we work with two examples of such scalarization functions. For both of these, we fix a maximum temporal perturbation level $\Delta_T^\textrm{max}\in \mathbb{Z}_{\geq 0}$ that we wish to robustify against. Then, for the first scalarization function, we prescribe a lower bound $\overline{\rho}^\varphi(\Delta_T)$ on $\rho^\varphi (x,0)(\Delta_T)$ for $0\leq \Delta_T \leq \Delta_T^\textrm{max}$. With that, we take
\begin{equation}\label{eq:scalarization-1}
    f(\rho^\varphi (x,0)) := \min_{0\leq \Delta_T \leq \Delta_T^\textrm{max}} \bigg( \rho^\varphi(x,0)(\Delta_T) - \overline{\rho}^\varphi(\Delta_T) \bigg),
\end{equation}
so that \eqref{eq:scalar_implication} with $\varepsilon=0$ ensures  $\rho^\varphi(x,0)(\Delta_T) \ge  \overline{\rho}^\varphi(\Delta_T)$ for all $0\leq \Delta_T \leq \Delta_T^\textrm{max}$, i.e., $\{(\overline{\rho}^\varphi(\Delta_T), \Delta_T) \in \Omega \mid 0\leq \Delta_T \leq \Delta_T^\textrm{max}\} \subseteq D^\varphi(x,0)$.

Second, as a simpler option, we consider the special case where $\overline{\rho}^\varphi(\Delta_T)$ is constant. Specifically, we set
\begin{equation}\label{eq:worst-DX}
    f(\rho^\varphi (x,0)) := \min_{0\leq \Delta_T \leq \Delta_T^\textrm{max}} \rho^\varphi(x,0)(\Delta_T)
\end{equation}
and choose $\varepsilon>0$ to fix a minimum spatial robustness under any temporal perturbation up to the level $\Delta_T^\textrm{max}$. Note that $\rho^\varphi(x,t)(\cdot)$ is nonincreasing, and the minimum is hence attained at $\Delta_T= \Delta_T^\textrm{max}$. Consequently, \eqref{eq:worst-DX} reduces to $f(\rho^\varphi (x,0)) = \rho^\varphi(x,0)(\Delta_T^\textrm{max})$, meaning that the STR Pareto envelope needs to be computed at only one point. Thus, this scalarization method is computationally cheaper than the first. At the same time, it is less expressive and does not allow us to influence the shape of the Pareto curve.

In this setting, we investigate the following problem.

\begin{problem}\label{prob:planning-problem}
    Given an STL formula $\varphi$ with horizon $H_\varphi<\infty$ and an LTI system with dynamics \eqref{eq:LTI-dyn}, find a state trajectory $x(t)$, $t\in[0; H_\varphi]$, and an input sequence $u(t)$, $t\in[0; H_\varphi-1]$, that solve
\begin{subequations}\label{eq:problem}
\begin{align}
    &\min_{x,\, u} &&-f(\rho^\varphi(x,0)) + \sum_{t=0}^{H_\varphi-1} J(x(t), u(t)),\\
    &\subjto && x(t) = x_t \hspace{0.8em} \forall t\in [-\Delta_T^\textrm{max}; 0],\\
    & && x(t+1) = Ax(t) + Bu(t) \quad \forall t\in[0;H_\varphi-1],\\
    & && f(\rho^\varphi(x,0)) \geq \varepsilon, \label{eq:problem-setup-satisfaction}
\end{align}
\end{subequations}
where $J:\mathbb{R}^n\times \mathbb{R}^{n_u} \to \mathbb{R}$ is a chosen stage cost.
\end{problem}

Depending on the specific control objectives, both cost terms in Problem~\ref{prob:planning-problem} are optional. On the other hand, the constraint \eqref{eq:problem-setup-satisfaction} is imperative to ensure robust satisfaction of the specifications\footnote{Even if only $-f(\rho^\varphi(x,0))$ is used as objective function, \eqref{eq:problem-setup-satisfaction} needs to be imposed to ensure that infeasible problems are identified.}. Note that initial conditions $x(t)=x_t\in \mathbb{R}^n$ are imposed for $t\in[-\Delta_T^\textrm{max}; 0]$, that is, in the time-window of size $\Delta_T^\textrm{max}$ preceding the task, as opposed to only $x(0)=x_0$. This is necessary to reason about temporal perturbations at times $t=0$ to $t=\Delta_T^\textrm{max}$.

In the remaining sections of this paper, we tackle Problem~\ref{prob:planning-problem} by developing a MILP encoding of the STR robust semantics. Such encoding turns the planning problem \eqref{eq:problem} into a MILP itself, provided $f$ and $J$ can also be encoded as such. Both of the above examples for $f$ satisfy this criterion, while appropriate choices for the stage cost include the $1$- or $\infty$-norms of the state and/or the input.

\section{MILP Encoding of the Robust Semantics}\label{sec:encoding}
Building on the observation that the robust semantics can be computed through minima and maxima, operations that can be encoded as MILP constraints, we derive a MILP encoding of the Pareto front given by the robust semantics. For easier exposition of our results, we consider a fixed signal $x\in \mathcal{S}$ here. We extend our methods to LTI dynamics in Section~\ref{sec:dynamics} to solve the planning problem \eqref{eq:problem}.

\subsection{Encoding Polyhedral Predicates}\label{sec:MILP-predicates}

The first step towards encoding the STR robust semantics is encoding STR for a predicate $\mu$, that is, encoding $\rho^{\mu}(x,t)= \str^{\mu}(x,t)$. To that end,  we recall a result from \cite{schon_spatiotemporal_2026} that reveals what needs to be computed to obtain $\rho^\mu(x,t)(\Delta_T)$. In particular, we use the signed distance function $\sd:\mathbb{R}^n \times 2^{\mathbb{R}^n}\to \mathbb{R}$, defined as
\begin{equation*}
    \sd(z, S) := \begin{cases}
        \inf_{y\in \partial S} \abs{z-y} & \textrm{if}\hspace{0.5em} z\in S,\\
        -\inf_{y\in \partial S} \abs{z-y} & \textrm{if}\hspace{0.5em} z\notin S,
    \end{cases}
\end{equation*}
which allows us to state the following lemma.

\begin{lemma}[STR with respect to a predicate]\label{lem:str-mu}
    Let $\mu$ be a predicate of the form \eqref{eq:predicate} described by a polyhedron $O^\mu$ in \eqref{eq:polytope-O}, $x\in \mathcal{S}$ a signal, $t \geq 0$ a time, and $\Delta_T\in[0;\Delta_T^\textrm{max}]$ a temporal disturbance level. Then,
    \begin{equation*}
        \rho^\mu(x,t)(\Delta_T) = \min_{\delta_T\in[-\Delta_T;\Delta_T]^n} \sd\big(\sigma(x, \delta_T)(t), O^\mu\big),
    \end{equation*}
    whenever the right-hand side is nonnegative, and $\rho^\mu(x,t)(\Delta_T) = -\infty$ otherwise.
\end{lemma}
\begin{proof}
    See \cite[Lemma~1]{schon_spatiotemporal_2026} and the surrounding discussion. Note, in particular, that the sets \eqref{eq:polytope-O} are closed and convex.
\end{proof}

Motivated by Lemma~\ref{lem:str-mu}, we compute the signed distance of $x(t)$ from $O^\mu$ under every possible temporal disturbance up to the level $\Delta_T^\textrm{max}$. That is, we seek
\begin{equation}
    d_\mu^\star(t, \delta_T) := \sd(\sigma(x, \delta_T)(t), O^\mu)
\end{equation}
for each $\delta_T \in[-\Delta_T^\textrm{max}; \Delta_T^\textrm{max}]^n$.

For a point $z\in O^\mu$, the signed distance $\sd(z, O^\mu)$ can be computed by taking the minimum over the distances between $z$ and each face of $O^\mu$. Hence, $d_\mu^\star(t, \delta_T)$ can be encoded as
\begin{equation}\label{eq:sd-faces-min}
    d_\mu^\star(t, \delta_T) = \min_{j\in [1;m]} h_j - g_j^\top\sigma(x, \delta_T)(t)
\end{equation}
whenever $(\sigma(x, \delta_T), t)\models \mu$, while \eqref{eq:sd-faces-min} returns $d_\mu^\star(t, \delta_T)<0$ otherwise. This is formalized in the next result.
\begin{lemma}[Signed distance encoding]\label{lem:signed-distance}
    Let $\mu$ be a predicate of the form \eqref{eq:predicate} described by a polyhedron  $O^\mu$ in \eqref{eq:polytope-O}. Furthermore, let
    \begin{equation*}
        \gamma^\mu(z) := \min_{j\in[1;m]}\gamma_j(z),
    \end{equation*}
    where $\gamma_j(z) := h_j - g_j^\top z$ for $z\in\mathbb{R}^n$. Then, we have $\gamma^\mu(z) \geq 0$ if and only if $z\in O^\mu$. Moreover, we have $\gamma^\mu(z) = \sd(z, O^\mu)$ if $z\in O^\mu$, and $\sd(z, O^\mu)\leq\gamma^\mu(z)<0$ if $z\notin O^\mu$.    
\end{lemma}
\begin{proof}
    Let $z\in O^\mu$ and $y\in\partial O^\mu$. Since $O^\mu$ is closed, $y$ lies in $O^\mu$ and satisfies $g_i^\top y = h_i$ for some $i$. Since $\abs{g_i} = 1$, the Cauchy-Schwarz inequality gives
    \begin{equation}
        \abs{z-y}\geq g_i^\top(y-z) = \gamma_i(z)\geq\gamma^\mu(z).
    \end{equation}
    This holds for any $y\in\partial O^\mu$, meaning that $\sd(z, O^\mu)\geq\gamma^\mu(z)$.

    Conversely, pick $j$ with $\gamma_j(z) = \gamma^\mu(z)$ and let $y := z + \gamma^\mu(z)\, g_j$ so that $\abs{z-y} = \gamma^\mu(z)$. Then, $g_j^\top y = h_j$ and
    \begin{equation}
        g_i^\top y\leq g_i^\top z + \gamma^\mu(z)\leq g_i^\top z + \gamma_i(z) = h_i
    \end{equation}
    for all $i$, using $\gamma^\mu(z)\geq 0$ and $g_i^\top g_j\leq 1$. Thus, $y\in\partial O^\mu$ because $y\in O^\mu$ and $y + \varepsilon g_j\notin O^\mu$ for any $\varepsilon>0$. Hence, $\sd(z, O^\mu)\leq\abs{z-y} = \gamma^\mu(z)$. These two results imply that $\sd(z, O^\mu)= \gamma^\mu(z)$ if $z\in O^\mu$. 

    Let now instead $z\notin O^\mu$ and pick $j$ with $\gamma_j(z) = \gamma^\mu(z)$. It is immediate that $\gamma^\mu(z)<0$. Moreover, every $y\in\partial O^\mu\subseteq O^\mu$ satisfies $g_j^\top y\leq h_j$ and hence
    \begin{equation}
        \abs{z-y}\geq g_j^\top(z-y)\geq g_j^\top z - h_j = -\gamma^\mu(z).
    \end{equation}
    Therefore, $\sd(z, O^\mu)\leq\gamma^\mu(z)<0$.
    
    It follows that $\gamma^\mu(z) \geq 0$ if and only if $z\in O^\mu$.
\end{proof}

Using Lemma \ref{lem:str-mu} and $d_\mu^\star(t, \delta_T)$, $\delta_T\in[-\Delta_T^\textrm{max}; \Delta_T^\textrm{max}]^n$, we then find $\rho^\mu(x,t)(\Delta_T)$ for each fixed $\Delta_T\in[0;\Delta_T^\textrm{max}]$ by taking the minimum over all possible temporal disturbances. That is, we set
\begin{equation}\label{eq:r-mu-min}
    r_\mu^\star(t, \Delta_T) := \min_{\delta_T \in[-\Delta_T; \Delta_T]^n} d_\mu^\star(t, \delta_T).
\end{equation}
As proven next, this indeed yields
\begin{equation}
    r_\mu^\star(t, \Delta_T) = \rho^\mu(x,t)(\Delta_T)
\end{equation}
if $(\sigma(x, \delta_T), t)\models \mu$ for all $\delta_T \in[-\Delta_T; \Delta_T]^n$, in other words, if there exists $\Delta_X \in \ennR$ such that the spatiotemporal robustness of $x$ at time $t$ with respect to $\mu$ is at least $(\Delta_X, \Delta_T)$.

\begin{lemma}[Exactness of the predicate encoding]\label{lem:predicate-encoding}
    Consider the setup of Lemma~\ref{lem:signed-distance}. Let $x\in \mathcal{S}$ be a signal, $t \geq 0$ a time, $\Delta_T\in\mathbb{Z}_{\geq 0}$ a temporal perturbation level, and
        \begin{equation*}
            r := \min_{\delta_T\in[-\Delta_T; \Delta_T]^n}\gamma^\mu(\sigma(x, \delta_T)(t)).
        \end{equation*}
        If $r\geq 0$, then $\rho^\mu(x, t)(\Delta_T) = r$. If $r<0$, then $(\Delta_X, \Delta_T)\notin D^\mu(x, t)$ for any $\Delta_X\geq 0$.
\end{lemma}
\begin{proof}
    Observe that $r<0$ if and only if $\sigma(x, \delta_T)(t) \notin O^\mu$ for some $\delta_T\in[-\Delta_T; \Delta_T]^n$. By the definition \eqref{eq:D-phi} of $D^\varphi(x,t)$, this already proves the $r<0$ case.
    
    Let $r\geq0$. Then, by the above and Lemma~\ref{lem:signed-distance}, we have
    \begin{equation}
        \gamma^\mu(\sigma(x, \delta_T)(t)) = \sd(\sigma(x, \delta_T)(t), O^\mu)
    \end{equation}
    for all $\delta_T\in[-\Delta_T; \Delta_T]^n$. The claim then follows from Lemma~\ref{lem:str-mu}.    
\end{proof}

Lemma \ref{lem:predicate-encoding} shows that spatiotemporal robustness of a polyhedral predicate can be computed by taking minima over affine combinations of readily available variables. Hence, we can encode $\rho^\mu(x,t)(\Delta_T)$ in a set of MILP constraints using the big-M method, recalled in Appendix~\ref{app:big-M}, for each $\Delta_T\in [0; \Delta_T^\textrm{max}]$. In particular, to encode \eqref{eq:sd-faces-min} for all $\delta_T\in[-\Delta_T^\textrm{max}; \Delta_T^\textrm{max}]^n$, we use the decision variables
\begin{subequations}\label{eq:sd-encoding}
        \begin{align}
            & d_\mu^\star (t, \delta_T) \in \mathbb{R},  && \delta_T\in[-\Delta_T^\textrm{max}; \Delta_T^\textrm{max}]^n,\\
            & q_\mu^j(t, \delta_T) \in \{0,1\}, && \delta_T\in[-\Delta_T^\textrm{max}; \Delta_T^\textrm{max}]^n, \quad j\in [1;m]
        \end{align}
    and impose, for each $\delta_T\in[-\Delta_T^\textrm{max}; \Delta_T^\textrm{max}]^n$, the constraints
        \begin{align}  
            & \sum_{j=1}^m q_\mu^j(t, \delta_T) = 1, \\
            & d_\mu^\star(t, \delta_T) \leq h_j - g_j^\top \sigma(x, \delta_T)(t) \qquad \forall j\in [1;m], \\ 
            & d_\mu^\star(t, \delta_T) \geq h_j - g_j^\top \sigma(x, \delta_T) (t) - (1-q_\mu^j(t, \delta_T)) M \quad \forall j\in [1;m], 
        \end{align}
\end{subequations}
 where $M \gg 0$ is a big-$M$ constant, so that $q_\mu^j(t, \delta_T) = 1$ if and only if the closest face of $O^\mu$ to $\sigma(x, \delta_T)(t)$ is face $j$ (up to ties).

Similarly, $r_\mu^\star(t, \Delta_T)$ can be computed by taking the minimum \eqref{eq:r-mu-min} through a MILP. We note that this computation must be carried out for each $\Delta_T\in[0;\Delta_T^\textrm{max}]$.  However, encoding \eqref{eq:r-mu-min} independently for each $\Delta_T$ is inefficient since that would explore the hypercube $[-\Delta_T'; \Delta_T']^n$ during the computation corresponding to each $\Delta_T \geq \Delta_T'$. Instead, inspired by \cite{schon_spatiotemporal_2026}, we exploit the monotonicity of $\rho^\mu(x,t)(\cdot)$ and compute $r_\mu^\star(t, \Delta_T)$ recursively as
\begin{equation}
    r_\mu^\star(t, \Delta_T) = \min\bigg\{r_\mu^\star(t, \Delta_T-1), \min_{\delta_T \in\partial [-\Delta_T; \Delta_T]^n} d_\mu^\star(t, \delta_T) \bigg\},
\end{equation}
where $\partial [-\Delta_T; \Delta_T]^n = [-\Delta_T; \Delta_T]^n\backslash [-\Delta_T+1; \Delta_T-1]^n$, for $1\leq\Delta_T\leq\Delta_T^\textrm{max}$, while we have $r_\mu^\star(t, 0) = d_\mu^\star (t, 0)$ for $\Delta_T=0$. It is easy to see that this recursive definition is equivalent to \eqref{eq:r-mu-min}. 

The MILP encoding of $r_\mu^\star(t, \Delta_T)$ for each $\Delta_T\in[1;\Delta_T^\textrm{max}]$ then consists of the decision variables
\begin{subequations}\label{eq:predicate-encoding}
        \begin{align}
            & r_\mu^\star(t, \Delta_T) \in \mathbb{R},\\
            & p_\mu (t, \Delta_T, \delta_T) \in \{0,1\}, \quad \delta_T\in\partial [-\Delta_T; \Delta_T]^n,\\
            & \overline{p}_\mu (t, \Delta_T)\in \{0,1\},
        \end{align}
    and constraints
        \begin{align}
            & \overline{p}_\mu (t, \Delta_T) + \sum_{\delta_T\in\partial [-\Delta_T; \Delta_T]^n} p_\mu(t, \Delta_T, \delta_T) = 1,\label{eq:29a}\\
            & r_\mu^\star(t, \Delta_T) \leq d_\mu^\star(t, \delta_T) \qquad \forall \delta_T\in\partial [-\Delta_T; \Delta_T]^n, \\
            & r_\mu^\star(t, \Delta_T) \leq r_\mu^\star(t, \Delta_T-1),\\
            & r_\mu^\star(t, \Delta_T) \geq d_\mu^\star(t, \delta_T) - (1-p_\mu(t, \Delta_T, \delta_T))M \nonumber \\
            & \contd \forall \delta_T\in\partial [-\Delta_T; \Delta_T]^n,\\
            & r_\mu^\star(t, \Delta_T) \geq r_\mu^\star(t, \Delta_T-1) - (1-\overline{p}_\mu(t, \Delta_T))M.
        \end{align}
\end{subequations}
Note that \eqref{eq:29a} imposes that either $\overline{p}_\mu(t, \Delta_T)=1$ or $p_\mu(t, \Delta_T, \delta_T)=1$ for some $\delta_T\in\partial [-\Delta_T; \Delta_T]^n$. The remaining constraints enforce that $\overline{p}_\mu(t, \Delta_T)=1$ if and only if $r_\mu^\star(t, \Delta_T)= r_\mu^\star(t, \Delta_T-1)$ and that $p_\mu(t, \Delta_T, \delta_T)=1$ if and only if the worst-case temporal disturbance from $[-\Delta_T; \Delta_T]^n$ for the robustness of $\mu$ is $\delta_T\in\partial [-\Delta_T; \Delta_T]^n$, that is, $\text{argmin}_{\delta_T \in[-\Delta_T; \Delta_T]^n} d_\mu^\star(t, \delta_T)\in\partial [-\Delta_T; \Delta_T]^n$.

For these encodings to be feasible, the constant $M$ needs to be chosen sufficiently large; see Appendix~\ref{app:big-M} for the details. This is a standard requirement and always possible if the operating domain is bounded, which is generally a very mild assumption \cite{raman_model_2014, kurtz_mixed-integer_2022}.

\subsection{Encoding Boolean and Temporal Operators}\label{sec:MILP-naive}

Building on the MILP encoding of polyhedral predicates in Section~\ref{sec:MILP-predicates}, we proceed with a MILP encoding of the STR robust semantics from Definition~\ref{def:STR-semantics}, following the recursive structure of the latter. In particular, suppose that $\varphi'$ and $\varphi''$ admit MILP encodings such that $r_{\varphi'}^\star(t, \Delta_T) = \rho^{\varphi'}(x, t)(\Delta_T)$ and $r_{\varphi''}^\star(t, \Delta_T) = \rho^{\varphi''}(x, t)(\Delta_T)$ for $\Delta_T\in[0; \Delta_T^\textrm{max}]$ and $0\le t\le H_\varphi$. Then, the encoding of the operators \eqref{eq:STL-syntax} over $\varphi'$ and, when relevant, ${\varphi''}$ follows the ideas below, where the variable $r_\varphi^\star(t,\Delta_T)$ encodes $\rho^\varphi (x,t)(\Delta_T)$ in each case. 

\textbf{Conjunction:} $\varphi = \varphi' \land {\varphi''}$. The point $\rho^\varphi (x,t)(\Delta_T)$ on the robust semantics Pareto front is captured by the continuous variable
\begin{align*}
    r_\varphi^\star(t, \Delta_T) &= \min\{r_{\varphi'}^\star(t, \Delta_T),\, r_{\varphi''}^\star(t, \Delta_T)\}.
\end{align*}

\textbf{Disjunction:} $\varphi = \varphi' \lor {\varphi''}$. Analogous to conjunction, we compute $\rho^\varphi (x,t)(\Delta_T)$ here as the continuous variable
\begin{align*}
    r_\varphi^\star(t, \Delta_T) &= \max\{r_{\varphi'}^\star(t, \Delta_T),\, r_{\varphi''}^\star(t, \Delta_T)\}.
\end{align*}

\textbf{Always:} $\varphi = G_{[a;b]} \varphi'$. The robust semantics take the minimum of $\rho^{\varphi'}(x,t)$ over the window $t\oplus[a;b]$, so we compute $\rho^\varphi (x,t)(\Delta_T)$ as the continuous variable
    \begin{align*}
        r_\varphi^\star(t, \Delta_T) &= \min_{\tau \in t\oplus [a;b]} r_{\varphi'}^\star(\tau, \Delta_T).
    \end{align*}

\textbf{Eventually:} $\varphi = F_{[a;b]} \varphi'$. Analogous to always, we compute $\rho^\varphi (x,t)(\Delta_T)$ here as the continuous variable
    \begin{align*}
        r_\varphi^\star(t, \Delta_T) &= \max_{\tau \in t\oplus [a;b]} r_{\varphi'}^\star(\tau, \Delta_T).
    \end{align*}

\textbf{Until:} $\varphi = \varphi' \mathbf{U}_{[a;b]} {\varphi''}$. Encoding the inner minimum in the robust semantics of the until operator separately for every $\tau\in t\oplus [a;b]$ would require a number of constraints and binary variables growing quadratically in $b$. Instead, we introduce auxiliary variables $z_{\varphi'}^\star(\tau, \Delta_T)$ for the running minimum of $r_{\varphi'}^\star(\tau', \Delta_T)$ over $\tau'\in [t;\tau]$, updated recursively, and $z_{\varphi',\varphi''}^\star(\tau, \Delta_T)$ for its minimum with $r_{\varphi''}^\star(\tau, \Delta_T)$. That is, we compute $\rho^\varphi (x,t)(\Delta_T)$ as
\begin{subequations}\label{eq:until-encoding}
    \begin{align}
    & z_{\varphi'}^\star (t+a, \Delta_T) = \min_{\tau\in [t; t+a]} r_{\varphi'}^\star(\tau, \Delta_T),\\
    & z_{\varphi'}^\star (\tau, \Delta_T) = \min \{z_{\varphi'}^\star (\tau-1, \Delta_T),\, r_{\varphi'}^\star(\tau, \Delta_T)\}, \nonumber \\
    & \contd \tau \in t\oplus [a+1; b],\\
    & z_{\varphi',\varphi''}^\star (\tau, \Delta_T) = \min \{z_{\varphi'}^\star (\tau, \Delta_T), r_{\varphi''}^\star(\tau, \Delta_T)\}, \hspace{0.5em} \tau \in t\oplus [a; b],\\
    & r_\varphi^\star(t, \Delta_T) = \max_{\tau \in t\oplus [a;b]} z_{\varphi', \varphi''}^\star (\tau, \Delta_T).
\end{align}
\end{subequations}

The corresponding sets of MILP constraints are direct applications of the big-$M$-method to capture these minima and maxima. The full details are presented in Appendix~\ref{app:naive-MILP-details}.

In summary, as a step towards solving Problem~\ref{prob:planning-problem}, we use the above to encode $\rho^\varphi(x,0)(\Delta_T)$ as $r_\varphi^\star(0, \Delta_T)$ for $\Delta_T=0,1,\dots,\Delta_T^\textrm{max}$. The complete procedure is summarized in Algorithm~\ref{alg:encoding}. In Algorithm~\ref{alg:encoding}, to determine the times $T$ at which the operators within $\varphi$ need to be encoded, we propagate the intervals of the temporal operators from the root of the parse tree toward its leaves. For example, if $\varphi:=\mathbf{F}_{[10; 20]}\mathbf{G}_{[5;15]}\mu$, then we encode the eventually operator at $t=0$, the always operator for each $t\in[10;20]$, and the predicate $\mu$ for each $t\in[10;20]\oplus[5;15]=[15;35]$.

\begin{algorithm}[t]
    \caption{MILP encoding of $\rho^\varphi(x,0)(\Delta_T)$ for $\Delta_T\in[0;\Delta_T^\textrm{max}]$. The argument $T\subseteq\mathbb{Z}$ is the set of times at which the current subformula in the recursion is encoded.}
    \label{alg:encoding}
    \begin{algorithmic}[1]
        \State $r_\varphi^\star(0, \cdot) \gets \Call{Encode}{\varphi, \{0\}}$
        \Procedure{Encode}{$\varphi$, $T$}
            \If{$\varphi = \mu$}
                \ForAll{$t\in T$}
                    \State add \eqref{eq:sd-encoding} for all $\delta_T\in[-\Delta_T^\textrm{max}; \Delta_T^\textrm{max}]^n$
                    \State set $r_\mu^\star(t, 0) = d_\mu^\star(t, 0)$
                    \State add \eqref{eq:predicate-encoding} for all $\Delta_T\in[1;\Delta_T^\textrm{max}]$
                \EndFor
                \State \Return $r_\mu^\star(t, \Delta_T)$ for each $t\in T$, $\Delta_T\in[0;\Delta_T^\textrm{max}]$
            \ElsIf{$\varphi = \varphi'\land\varphi''$ \textbf{or} $\varphi = \varphi'\lor\varphi''$}
                \State $r_{\varphi'}^\star \gets \Call{Encode}{\varphi', T}$
                \State $r_{\varphi''}^\star \gets \Call{Encode}{\varphi'', T}$
            \ElsIf{$\varphi = \mathbf{G}_{[a;b]}\varphi'$ \textbf{or} $\varphi = \mathbf{F}_{[a;b]}\varphi'$}
                \State $r_{\varphi'}^\star \gets \Call{Encode}{\varphi', T\oplus[a;b]}$
            \ElsIf{$\varphi = \varphi'\mathbf{U}_{[a;b]}\varphi''$}
                \State $r_{\varphi'}^\star \gets \Call{Encode}{\varphi', T\oplus[0;b]}$
                \State $r_{\varphi''}^\star \gets \Call{Encode}{\varphi'', T\oplus[a;b]}$
            \EndIf
            \State add the constraints of the top-level operator of $\varphi$ for all $t\in T$, $\Delta_T\in[0;\Delta_T^\textrm{max}]$
            \State \Return $r_\varphi^\star(t, \Delta_T)$ for each $t\in T$, $\Delta_T\in[0;\Delta_T^\textrm{max}]$
        \EndProcedure
    \end{algorithmic}
\end{algorithm}

\subsection{Exactness of the MILP Encoding}\label{sec:encoding-exactness}
We proceed by showing that the MILP encoding of the STR robust semantics from Sections~\ref{sec:MILP-predicates} and \ref{sec:MILP-naive} is exact.

\begin{theorem}[Exactness of the MILP encoding w.r.t. the robust semantics]\label{cor:exact-encoding}
    Let $\varphi$ be an STL formula, $x\in\mathcal{S}$ a signal, $t\geq 0$ a time, and $\Delta_T\in[0; \Delta_T^\textrm{max}]$ a temporal perturbation level. Suppose $r_\varphi^\star(t, \Delta_T)$ is computed through the appropriate set of MILP constraints from Sections~\ref{sec:MILP-predicates} and \ref{sec:MILP-naive}. Then, if $r_\varphi^\star(t, \Delta_T)\geq 0$, it satisfies
    \begin{equation*}
        r_\varphi^\star(t, \Delta_T)=\rho^\varphi(x,t)(\Delta_T).
    \end{equation*}
    Moreover, $r_\varphi^\star(t, \Delta_T)< 0$ implies $\rho^\varphi(x,t)(\Delta_T) < 0$.
\end{theorem}

The proof of Theorem~\ref{cor:exact-encoding} is deferred to the end of this section. It follows by structural induction, where the base step, namely that the encoding of STR with respect to a single predicate is exact, is provided by Lemma~\ref{lem:predicate-encoding}. For the inductive step, note that the MILP encoding consists of the same recursive minima and maxima as the robust semantics in Definition~\ref{def:STR-semantics}. The only difference is that, here, these extrema are taken over the functional envelopes, pointwise in $\Delta_T$, whereas Definition~\ref{def:STR-semantics} uses the product order on $\Omega$. In the following, we show that these are equivalent.

To that end, let $\mathcal{E}$ denote the set of nonincreasing functions $e:\ennZ\to\overline{\mathbb{R}}$, where $e(\infty) := \inf_{\Delta_T\in\mathbb{Z}_{\geq 0}} e(\Delta_T)$. In addition, we associate with each $e\in\mathcal{E}$ its hypograph
\begin{equation}\label{eq:hypo-front}
    \mathcal{H}(e) := \{(\Delta_X, \Delta_T)\in\Omega \mid \Delta_X\leq e(\Delta_T)\}
\end{equation}
and its Pareto front
\begin{equation}\label{eq:pareto-front}
    \mathcal{P}(e) := \max\mathcal{H}(e).
\end{equation}
It holds that $\mathcal{P}(e)_\downarrow = \mathcal{H}(e)$, see Appendix~\ref{app:pareto} for a detailed proof. For $e^1, \dots, e^m\in\mathcal{E}$, let $\min_{i\in[1;m]} e^i$ and $\max_{i\in[1;m]} e^i$ denote the pointwise minimum and maximum of $e^1, \dots, e^m$, respectively, defined as
\begin{subequations}\label{eq:pointwise-min-max}
\begin{align}
    \big(\min_{i\in[1;m]} e^i\big)(\Delta_T) &:= \min_{i\in[1;m]} e^i(\Delta_T),\\
    \big(\max_{i\in[1;m]} e^i\big)(\Delta_T) &:= \max_{i\in[1;m]} e^i(\Delta_T),
\end{align}
\end{subequations}
where $\Delta_T\in\mathbb{Z}_{\geq0}$, extended to $\ennZ$ as above. With that, the next lemma proves the equivalence of pointwise extrema along the envelopes and product-order extrema of Pareto sets. 

\begin{lemma}[Extrema over envelopes]\label{lem:envelope-extrema}
    Let $e^1, \dots, e^m\in\mathcal{E}$, with $m\geq 2$. Then, we have $\min_{i\in[1;m]} e^i\in\mathcal{E}$, $\max_{i\in[1;m]} e^i\in\mathcal{E}$, and
        \begin{align*}
            \min\{\mathcal{P}(e^1),\, \dots,\, \mathcal{P}(e^m)\} &= \mathcal{P}\left(\min_{i\in[1;m]} e^i\right),\\
            \max\{\mathcal{P}(e^1),\, \dots,\, \mathcal{P}(e^m)\} &= \mathcal{P}\left(\max_{i\in[1;m]} e^i\right).
        \end{align*}
\end{lemma}
\begin{proof}
    Let
    \begin{equation}\label{eq:e-min-max}
        \underline{e} := \min_{i\in[1;m]} e^i, \quad \overline{e} := \max_{i\in[1;m]} e^i,
    \end{equation}
    and consider $m=2$ first. Both $\underline{e}$ and $\overline{e}$ are nonincreasing on $\ennZ$ and are extended to $\infty$ as above, so $\underline{e}, \overline{e}\in\mathcal{E}$.
    
    To prove the last two claims, we need to show that the extrema hold pointwise on $\ennZ$. On $\mathbb{Z}_{\geq0}$, this follows from the definitions \eqref{eq:pointwise-min-max}, and what remains is to show
    \begin{equation}\label{eq:pointwise-min-inf}
        \underline{e}(\infty)=\min\{e^1(\infty),\, e^2(\infty)\}
    \end{equation}
    and
    \begin{equation}\label{eq:pointwise-max-inf}
        \overline{e}(\infty)=\max\{e^1(\infty),\, e^2(\infty)\}.
    \end{equation}
    Plugging in $\underline{e}(\infty) = \inf_{k\in\mathbb{Z}_{\geq 0}} \underline{e}(k)$ and similar for $e^1$ and $e^2$, \eqref{eq:pointwise-min-inf} follows since $\underline{e}(k)=\min\{e^1(k),\, e^2(k)\}$ for $k\in\mathbb{Z}_{\geq 0}$ and infima commute with minima.
    
    In \eqref{eq:pointwise-max-inf}, we have $\geq$ due to the max-min inequality. Conversely, for the inequality $\leq$, note that for every real $c>\max\{e^1(\infty),\, e^2(\infty)\}$, there are $k_1, k_2\in\mathbb{Z}_{\geq 0}$ with $e^1(k_1)<c$ and $e^2(k_2)<c$, so that $\overline{e}(\max\{k_1,\, k_2\})<c$ by monotonicity, which implies $\overline{e}(\infty) \leq c$.
    
    Hence, the identities \eqref{eq:e-min-max} hold pointwise on $\ennZ$, which yields $\mathcal{H}(\underline{e})=\mathcal{H}(e^1)\cap\mathcal{H}(e^2)$ and $\mathcal{H}(\overline{e})=\mathcal{H}(e^1)\cup\mathcal{H}(e^2)$. In addition,
    \begin{align}
        \min\{\mathcal{P}(e^1),\, \mathcal{P}(e^2)\} &= \max\left(\mathcal{P}(e^1)_\downarrow\cap\mathcal{P}(e^2)_\downarrow\right)\\
        & = \max\left(\mathcal{H}(e^1)\cap\mathcal{H}(e^2)\right)
    \end{align}
    by \eqref{eq:po-extrema} and using $\mathcal{P}(e)_\downarrow = \mathcal{H}(e)$, respectively. Plugging in the above then gives
    \begin{equation}
        \min\{\mathcal{P}(e^1),\, \mathcal{P}(e^2)\} = \max\mathcal{H}(\underline{e}) = \mathcal{P}(\underline{e}).
    \end{equation}

    We similarly obtain
    \begin{align}
        \max\{\mathcal{P}(e^1),\, \mathcal{P}(e^2)\} &= \max\left(\mathcal{P}(e^1)\cup\mathcal{P}(e^2)\right)\\
        &= \max\left(\mathcal{P}(e^1)_\downarrow\cup\mathcal{P}(e^2)_\downarrow\right)\\
        &= \max\left(\mathcal{H}(e^1)\cup\mathcal{H}(e^2)\right)\\
        &= \max\mathcal{H}(\overline{e})\\
        &= \mathcal{P}(\overline{e}).
    \end{align}
    Here, the second equality follows from the properties
    \begin{equation}\label{eq:downward-closure-properties}
        (A\cup B)_\downarrow = A_\downarrow\cup B_\downarrow, \quad \max A = \max A_\downarrow, 
    \end{equation}
    which are immediate from the definition of downward closure for any $A, B\subseteq\Omega$.
    
    For $m>2$, the claims follow by induction.
\end{proof}

With this result in hand, we can prove Theorem \ref{cor:exact-encoding}.

\begin{proof}[Proof of Theorem~\ref{cor:exact-encoding}]
    Since $\rho^\varphi(x,t)(\cdot)\in\mathcal{E}$ for any signal $x\in\mathcal{S}$, time $t\geq0$, and formula $\varphi$, Lemma~\ref{lem:envelope-extrema} shows that the functional envelope representation and the corresponding pointwise extrema are equivalent to the partial-order-based construction of the robust semantics in Definition~\ref{def:STR-semantics}. Since Lemma~\ref{lem:predicate-encoding} proves the base case, the claim then follows by structural induction.
\end{proof}

\subsection{Reducing the Number of Binary Variables}\label{sec:relaxation}

The MILP encoding of Sections~\ref{sec:MILP-predicates} and \ref{sec:MILP-naive}, which we refer to as the \emph{exact encoding} in the sequel, involves binary variables for every temporal disturbance realization in the hypercube $[-\Delta_T^\textrm{max}; \Delta_T^\textrm{max}]^n$, see \eqref{eq:sd-encoding} and \eqref{eq:predicate-encoding}, so that their number is exponential in the state-space dimension $n$. Since the best known upper bounds on the time complexity of solving a MILP are exponential in the number of binary variables \cite{lenstra1983integer}, we develop a modification of the encoding, inspired by \cite{kurtz_mixed-integer_2022}, that drastically reduces this number. A detailed complexity analysis of both encodings follows in Section~\ref{sec:complexity}.

Recall that each minimum in the exact encoding is realized by a block of big-$M$ constraints, which fixes a continuous variable $d$ to the minimum of $m$ values $c_1, c_2, \dots, c_m$ by enforcing
\begin{equation}\label{eq:relaxed-min}
    d\leq c_i \qquad \forall i = 1, 2, \dots, m,
\end{equation}
and by ensuring, through binary selector variables, that $d=c_i$ for some $i\in[1;m]$ (see Appendix~\ref{app:big-M} for full details). We construct the \emph{relaxed encoding} by modifying each of these blocks to retain only \eqref{eq:relaxed-min}, so that every minimum becomes a common lower bound on its arguments. Crucially, the binary selector variables are then removed from each minimum in the encoding. This affects the signed distances \eqref{eq:sd-encoding}, the predicate minima \eqref{eq:predicate-encoding}, conjunctions, the always operator, and the running minima of the until operator, none of which require any binary variables in the relaxed encoding.

The relaxed encoding remains sound, since the robust semantics of Definition~\ref{def:STR-semantics} compose subformulae through a tree of minima and maxima, operations which are nondecreasing in each of their arguments. Hence, replacing any minimum by a common lower bound on its arguments can only decrease the value at the root of the formula. Moreover, as proven below, this does not introduce additional conservatism in the planning problem.

\begin{theorem}[Soundness and tightness of the relaxed encoding]\label{thm:relaxation}
    Let $\varphi$ be an STL formula with syntax \eqref{eq:STL-syntax}, $x\in\mathcal{S}$ a signal, $t\geq 0$ a time, and $\Delta_T\in [0;\Delta_T^\textrm{max}]$ a temporal perturbation level. If $\rho^\varphi(x,t)(\Delta_T)\geq 0$, then we have that
    \begin{enumerate}
        \item[(i)] $r_\varphi^\star(t, \Delta_T) \leq\rho^\varphi(x,t)(\Delta_T)$ for any $r_\varphi^\star(t, \Delta_T)$ that satisfies the constraints of the relaxed encoding, and
        \item[(ii)] the MILP constraints of the relaxed encoding have a feasible point with $r_\varphi^\star(t, \Delta_T)=\rho^\varphi(x,t)(\Delta_T)$.
    \end{enumerate}
    Moreover, if $\rho^\varphi(x,t)(\Delta_T) < 0$, then $r_\varphi^\star(t, \Delta_T) < 0$ for any $r_\varphi^\star(t, \Delta_T)$ obtained via the relaxed encoding.
\end{theorem}
\begin{proof}
    \textit{(i)} Let $B_1, B_2, \dots, B_L$ denote the big-$M$ constraint blocks in the exact encoding, where $L$ is the number of extrema in the MILP, and let $y_1, y_2, \dots, y_L$ stand for the output variables, that is, the computed extrema of these blocks. We enumerate them so that each $B_\ell$ depends only on $x$ or $y_1, \dots, y_{\ell-1}$. Note that the encoding is constructed without any circular dependence, hence, such enumeration is always possible. The relaxed encoding consists of the same blocks, with the minima relaxed to \eqref{eq:relaxed-min}, and the variables $r_\varphi^\star(t, \Delta_T)$, $\Delta_T\in[0;\Delta_T^\textrm{max}]$, are among the output variables.

    Let $(\bar{y}, \bar{q})$ be a feasible point of the exact encoding, where $\bar{y}=(\bar{y}_1, \bar{y}_2,\dots, \bar{y}_L)$ and $\bar{q}$ is a vector of the corresponding binary decision variables. Similarly, let $(y, q)$ be feasible for the relaxed encoding. We show $y_\ell\leq\bar{y}_\ell$ for $\ell = 1, 2, \dots, L$ by induction. Since $B_1$ depends only on $x$, the arguments from which $y_1$ and $\bar{y}_1$ are computed are identical. It is then immediate from the replacement of minima with common lower bounds that $y_1\leq \bar{y}_1$.
    
    Assume $y_k\leq\bar{y}_k$ for all $k<\ell$. Denote by $c_i$ and $\bar{c}_i$ the arguments of $B_\ell$ evaluated at $(x, y_1, \dots, y_{\ell-1})$ and $(x, \bar{y}_1, \dots, \bar{y}_{\ell-1})$, respectively. Since every argument is affine in $x$ or equals $y_k$ for some $k<\ell$, the induction hypothesis gives $c_i\leq\bar{c}_i$ for all $i$. If $B_\ell$ is a minimum, we then have
    \begin{equation}
        y_\ell\leq\min_i c_i\leq\min_i\bar{c}_i = \bar{y}_\ell.
    \end{equation}
    If $B_\ell$ is a maximum, the corresponding variant of the big-$M$ method applied to both points yields 
    \begin{equation}
        y_\ell = \max_i c_i\leq\max_i\bar{c}_i = \bar{y}_\ell.
    \end{equation}
    
    For each $\Delta_T\in[0; \Delta_T^\textrm{max}]$, $r_\varphi^\star(t, \Delta_T) = y_\ell$ for some $\ell$. The claim then follows from Theorem~\ref{cor:exact-encoding}. The same arguments prove the $\rho^\varphi(x,t)(\Delta_T) < 0$ case.

    \textit{(ii)} The constraints of the relaxed encoding form a subset of the constraints of the exact encoding. Hence, any feasible point of the exact encoding remains feasible in the relaxed encoding. By Lemma~\ref{lem:predicate-encoding} and Theorem~\ref{cor:exact-encoding}, the components $r_\varphi^\star(t, \Delta_T)$ of any such feasible point equal $\rho^\varphi(x,t)(\Delta_T)$ for all $\Delta_T\in[0;\Delta_T^\textrm{max}]$, and, by assumption, the exact encoding is feasible.
\end{proof}

\begin{remark}
    Using STL in positive normal form is essential here. Indeed, in the presence of negation operators, the robust semantics would involve multiplication by $-1$, thereby breaking the chain of inequalities that makes such relaxation sound.
\end{remark}

Theorem~\ref{thm:relaxation} shows that $r_\varphi^\star(t, \Delta_T)$ is not unique in the relaxed encoding. Nevertheless, any value it can take underapproximates the robust semantics, and its feasible set contains $\rho^\varphi(x,t)(\Delta_T)$ itself. In planning, where $x$ is a decision variable, this result applies pointwise to every admissible $x$. Therefore, motion planning with the relaxed encoding certifies
\begin{equation}\label{eq:relaxation-underapprox}
   \rho^\varphi(x,0)(\Delta_T)\geq r_\varphi^\star(0, \Delta_T)
\end{equation}
for $\Delta_T\in[0;\Delta_T^\textrm{max}]$, as desired. By comparison, the exact encoding would guarantee equality as per Theorem~\ref{cor:exact-encoding}.

Additionally, any feasible point of the exact encoding remains feasible in the relaxed encoding. This has two important consequences for motion planning using the relaxed encoding. First, if the planning problem is feasible with a given lower bound on the robust semantics, then it is also feasible with the same lower bound imposed on $r_\varphi^\star(0, \cdot)$. Second, if a scalar robustness metric $f$ built from $r_\varphi^\star(0, \cdot)$ is maximized, the relaxation does not change the optimal value of $f$. In this case, the inequality \eqref{eq:relaxation-underapprox} may still be strict at those values of $\Delta_T$ that are not active constraints in the encoding of $f$ at its optimal point. For example, with the scalarization function \eqref{eq:scalarization-1}, \eqref{eq:relaxation-underapprox} holds with equality at each $\Delta_T$ where the minimum in \eqref{eq:scalarization-1} is attained, but may not be tight elsewhere. This is illustrated by an example in Section~\ref{sec:simulation}.

\section{Complexity of the MILP encoding}\label{sec:complexity}

It is well-known that solving mixed-integer linear programs is NP-hard in general \cite{karp1972reducibility}. The best known upper bounds on their time complexity are exponential in the number of binary variables and polynomial in the number of constraints and continuous variables \cite{lenstra1983integer}. Therefore, the number of binary variables in our MILP encoding is an important indicator of how well the method scales with formula size, formula horizon, and state-space dimension. In the following, we examine this question for both the exact and the relaxed encoding. In particular, the following theorem summarizes the complexity of the exact encoding.

\begin{theorem}[Complexity of the MILP encoding]\label{thm:complexity}
    Let $\varphi$ be an STL formula with syntax \eqref{eq:STL-syntax} and horizon $H_\varphi$. Let $\varphi$ contain $N$ predicates whose polyhedra are defined by at most $m_\textrm{max}$ half-spaces each, $K_\mathrm{B}$ Boolean operators ($\land$, $\lor$), and $K_\mathrm{T}$ temporal operators ($\mathbf{G}_I$, $\mathbf{F}_I$, $\mathbf{U}_I$). Let $n$ denote the dimension of the state space and $\Delta_T^\textrm{max}$ the maximal temporal perturbation level. Then, the exact MILP encoding of $\rho^\varphi(x,0)(\Delta_T)$ for all $\Delta_T\in[0;\Delta_T^\textrm{max}]$ contains at most
    \begin{multline}\label{eq:binary-count}
        N m_\textrm{max}\Big((H_\varphi+1)(2\Delta_T^\textrm{max}+1)^n - H_\varphi(2\Delta_T^\textrm{max})^n\Big)\\
        + N(H_\varphi+1)\Big((2\Delta_T^\textrm{max}+1)^n + \Delta_T^\textrm{max} - 1\Big)\\
        + (H_\varphi+1)(\Delta_T^\textrm{max}+1)\big(2K_\mathrm{B} + (5H_\varphi+4)K_\mathrm{T}\big)
    \end{multline}
    binary variables. That is, the number of binary variables is of order
    \begin{equation*}
        O\Big(N m_\textrm{max}\,(H_\varphi+1)\,(2\Delta_T^\textrm{max}+1)^n \;+\; (K_\mathrm{B}+K_\mathrm{T})\,(H_\varphi+1)^2\,(\Delta_T^\textrm{max}+1)\Big).
    \end{equation*}
\end{theorem}
\begin{proof}
    See Appendix~\ref{app:complexity-proofs}.
\end{proof}

Theorem~\ref{thm:complexity} shows that the number of binary variables in the exact encoding grows exponentially with the state dimension $n$ and quadratically with the horizon $H_\varphi$.
On the other hand, Theorem~\ref{thm:complexity-relaxed} below shows that the relaxed encoding removes the dominant terms of \eqref{eq:binary-count} entirely.

\begin{theorem}[Complexity of the relaxed encoding]\label{thm:complexity-relaxed}
    In the setting of Theorem~\ref{thm:complexity}, let $K_\lor$, $K_\mathrm{F}$, and $K_\mathrm{U}$ denote the numbers of disjunction, eventually, and until operators in $\varphi$, respectively. Then, the relaxed encoding of $\rho^\varphi(x,0)(\Delta_T)$ for all $\Delta_T\in[0;\Delta_T^\textrm{max}]$ contains at most
    \begin{equation}\label{eq:binary-count-relaxed}
        (H_\varphi+1)(\Delta_T^\textrm{max}+1)\big(2K_\lor + (H_\varphi+1)(K_\mathrm{F} + K_\mathrm{U})\big)
    \end{equation}
    binary variables. That is, $O\big((K_\lor + K_\mathrm{F} + K_\mathrm{U})(H_\varphi+1)^2(\Delta_T^\textrm{max}+1)\big)$. 
\end{theorem}
\begin{proof}
    See Appendix~\ref{app:complexity-proofs}.
\end{proof}

In particular, the number of binary variables is independent of the number of predicates $N$ and the state dimension $n$. The predicates and the faces of the polyhedra still determine the number of continuous variables and constraints, which, however, only enter polynomially in the complexity of solving the MILP \cite{lenstra1983integer}.

\section{STR Motion Planning via the MILP Encoding}\label{sec:dynamics}
The MILP encoding from Section~\ref{sec:encoding} treats the signal $x$ as given, while Problem \ref{prob:planning-problem}  asks us to find $x$. Notice, in this regard, that treating the components of $x$ as decision variables preserves the linearity of the constraints. Indeed, the shift map $\sigma$ merely selects the components to which a constraint should apply, and the only further operations on $x$ are addition and inner products with constant vectors.

Hence, to address Problem \ref{prob:planning-problem}, we replace the fixed signal $x$ in the MILP encoding of Section~\ref{sec:encoding} with decision variables $x(t)$ for $t\in [0; H_\varphi]$ and $u(t)$ for $t\in[0; H_\varphi-1]$, subject to the dynamics \eqref{eq:LTI-dyn} for each $t \in [0; H_\varphi-1]$. A solution to Problem~\ref{prob:planning-problem} with the first scalarization function from Section~\ref{sec:problem} is then the following.

\begin{corollary}\label{cor:solution-1}
    Consider the setup of Problem~\ref{prob:planning-problem} with the scalarization function \eqref{eq:scalarization-1}. Let $r_\varphi^\star(0, \Delta_T)$ denote either the exact or the relaxed encoding of $\rho^\varphi(x,0)(\Delta_T)$ for $\Delta_T\in [0;\Delta_T^\textrm{max}]$. Then, the following MILP yields a state and input trajectory that solves Problem~\ref{prob:planning-problem}.
    \begin{subequations}\label{eq:planning-tradeoff1}
    \begin{align}
        &\min_{x,\, u} && -f^\star + \sum_{t=0}^{H_\varphi-1} J(x(t), u(t)),\\
        &\subjto && x(t) = x_t \hspace{0.8em} \forall t\in [-\Delta_T^\textrm{max}; 0],\\
        & && x(t+1) = Ax(t) + Bu(t) \hspace{0.8em} \forall t\in [0; H_\varphi-1],\\
        & && \textrm{MILP encoding of} \hspace{0.4em} r_\varphi^\star(0, \Delta_T) \hspace{0.6em} \forall \Delta_T\in [0; \Delta_T^\textrm{max}],\\
        & && f^\star \leq r_\varphi^\star(0, \Delta_T) - \overline{\rho}^\varphi(\Delta_T) \hspace{0.8em} \forall \Delta_T\in [0; \Delta_T^\textrm{max}],\\
        & && f^\star \geq 0.
    \end{align}
\end{subequations}
    Moreover, \eqref{eq:planning-tradeoff1} is feasible if and only if \eqref{eq:problem} is feasible.
\end{corollary}

Note that the relaxed minimum encoding is used in \eqref{eq:planning-tradeoff1} to encode the scalarized robustness metric $f^\star$. 
The planning problem with the second scalarization method from Section~\ref{sec:problem} is solved similarly.

\begin{corollary}
    Consider the setup of Corollary~\ref{cor:solution-1}, but with the scalarization function \eqref{eq:worst-DX} with a chosen $\varepsilon>0$. Then, solutions of the following MILP solve Problem~\ref{prob:planning-problem}.
    \begin{subequations}\label{eq:planning-tradeoff2}
    \begin{align}
        &\min_{x,\, u} && -r_\varphi^\star(0, \Delta_T^\textrm{max})+ \sum_{t=0}^{H_\varphi-1} J(x(t), u(t)),\\
        &\subjto && x(t) = x_t \hspace{0.8em} \forall t\in [-\Delta_T^\textrm{max}; 0],\\
        & && x(t+1) = Ax(t) + Bu(t) \hspace{0.8em} \forall t\in [0; H_\varphi-1], \label{eq:dynamics-constraint}\\
        & && \textrm{MILP encoding of} \hspace{0.5em} r_\varphi^\star(0, \Delta_T^\textrm{max}), \\
        & && r_\varphi^\star(0, \Delta_T^\textrm{max}) \geq \varepsilon.
    \end{align}
    \end{subequations}
    Moreover, \eqref{eq:planning-tradeoff2} is feasible if and only if \eqref{eq:problem} is feasible.
\end{corollary}

The variables appearing in the encoding of the robust semantics are, of course, decision variables in \eqref{eq:planning-tradeoff1} and \eqref{eq:planning-tradeoff2}. They are suppressed merely for the sake of conciseness.

Both planning problems can be solved with either the exact or the relaxed encoding, without losing the robustness guarantee. At the same time, it is worth recalling  that at a solution of the planning problem with the relaxed encoding, $r_\varphi^\star(0, \Delta_T)$ returns an underapproximation of $\rho^\varphi(x,0)(\Delta_T)$ that is not necessarily tight.

\section{Numerical Examples}\label{sec:simulation}

\begin{table*}[t]
    \centering
    \begin{tabular}{c|c|c|c|c|c|c|c|c|c}
        Task & $\Delta_T^\textrm{max}$ & Maximize STR? & Allowed & Constraints & \multicolumn{2}{c}{Variables} & \multicolumn{3}{|c}{Solve time [s]}\\ 
        & & & optimality gap & & \multicolumn{1}{c}{binary} & \multicolumn{1}{c|}{continuous} & \multicolumn{1}{c}{encoding} & \multicolumn{1}{c}{CVXPY} & \multicolumn{1}{c}{Gurobi} \\ 
        \hline
        $\varphi$ & 4 & Yes & 3\% & 67465 & 4485 & 8944 & 0.65 & 9.10 & 717.78\\
        $\varphi$ & 4 & No & 3\% & 67465 & 4485 & 8944 & 0.65 & 9.01 & 59.40\\
        $\varphi$ & 4 & Yes & 10\% & 67465 & 4485 & 8944 & 0.65 & 9.02 & 59.93\\
        $\varphi$ & 4 & No & 10\% & 67465 & 4485 & 8944 & 0.64 & 8.90 & 29.19\\
        $\varphi$ & 3 & Yes & 3\% & 45737 & 3588 & 6656 & 0.49 & 5.18 & 294.72\\
        $\varphi$ & 3 & No & 3\% & 45737 & 3588 & 6656 & 0.47 & 4.96 & 38.25\\
        $\varphi$ & 2 & Yes & 3\% & 28553 & 2691 & 4664 & 0.32 & 2.65 & 95.95\\
        $\varphi$ & 2 & No & 3\% & 28553 & 2691 & 4664 & 0.30 & 2.64 & 15.76\\
        $\varphi_{\textrm{cruise}}$ & 4 & Yes & 3\% & 12442 & 215 & 2501 & 0.12 & 0.93 & 0.87\\
        $\mathbf{F}_{[50;52]}\mathbf{G}_{[0;2]}\mu_{g}$ & 4 & Yes & 3\% & 17138 & 15 & 2538 & 0.12 & 1.12 & 0.20
    \end{tabular}
    \caption{Complexity and solve times of each example.}
    \label{tab:solve-times}
\end{table*}

As our main example, we consider a logistics drone that must deliver a package to a goal zone, lying inside a descent zone, in the time window $[50; 52]$, then stay there for $2$ further time steps. There are three emergency landing sites along the way, and it must fly over one of these or the descent zone every $12$ time steps or more frequently, until the goal is within $12$ steps. Moreover, from time $t=10$ until reaching the descent zone, it must fly above an altitude of $1.5$ units. To express this in STL, we define the predicates $\mu_{e_i}$, $i=1,2,3$, $\mu_g$, $\mu_c$, and $\mu_d$, corresponding to the three emergency sites, the goal zone, the cruise altitude, and the descent zone, respectively. With position coordinates denoted by $(x_1, x_2, x_3)$, we set $\mu_{e_1} := ((x_1, x_2) \in [0, 2]\times[1,3])$, $\mu_{e_2} := ((x_1, x_2) \in [1, 3]\times[4,6])$, $\mu_{e_3} := ((x_1, x_2) \in [4, 6]\times[7,9])$, $\mu_g := ((x_1, x_2, x_3)\in [9, 10]\times [10, 11] \times [0, 0.5])$, $\mu_c := (x_3\geq 1.5)$, and $\mu_d := ((x_1, x_2)\in[7, 10]\times[8,11])$. Using these predicates, the task described above can be broken down into
\begin{align*}
    &\varphi_{\textrm{goal}} := \mathbf{G}_{[12;14]} \mu_g,\\
    &\varphi_{\textrm{reach}} := \mathbf{F}_{[0; 12]} \left( \left( (\mu_{e_1} \lor \mu_{e_2}) \lor \mu_{e_3} \right) \lor \mu_d \right), \\
    &\varphi_{\textrm{cruise}} := \mathbf{G}_{[10; 10]}\big(\mu_c \mathbf{U}_{[0; 42]} \mu_d \big),
\end{align*}
so that the complete task is specified as
\begin{equation*}
    \varphi := \left(\varphi_{\textrm{reach}} \mathbf{U}_{[38; 40]} \varphi_{\textrm{goal}}\right) \land \varphi_{\textrm{cruise}}.
\end{equation*}
The horizon is $H_\varphi = 54$.

We consider a simplified kinematics model of the drone, namely, a double integrator with exact zero-order hold discretization (with sampling period 1). That is, we have a 6-dimensional LTI system of the form \eqref{eq:LTI-dyn} with
\begin{equation*}
    A = \begin{bmatrix}
        I_3 & I_3 \\ 0_{3\times 3} & I_3
    \end{bmatrix}, \qquad B = \begin{bmatrix}
        \frac{1}{2} I_3 \\ I_3
    \end{bmatrix},
\end{equation*}
where the first three components of the state are the position coordinates $(x_1, x_2, x_3)$ and the last three are the velocity $v:=(v_1, v_2, v_3)$. We assume the latter is constrained by $\abs{v(t)}_\infty \leq 0.7$ for all $t\in[0;H_\varphi]$, and consider a similar $\infty$-norm bound of $0.5$ on the input. As stage cost, we take $0.01\cdot\big(\abs{v(t)}_1 + \abs{u(t)}_1\big)$.

For our experiments, we consider $\Delta_T^\textrm{max}=4$ and use the first scalarization function in equation \eqref{eq:scalarization-1} from Section~\ref{sec:problem}, with $\overline{\rho}^\varphi(\Delta_T) := 0.2, 0.1, 0.05, 0.01, 0.005$ for $\Delta_T=0, 1, 2, 3, 4$, respectively. We use the relaxed MILP encoding due to its lower complexity.

We implemented our spatiotemporally robust motion planning method in Python, using Gurobi \cite{gurobi} through CVXPY \cite{diamond2016cvxpy} to solve the arising MILPs\footnote{Code: \url{https://doi.org/10.5281/zenodo.24723573}.}. All experiments were carried out on a MacBook Pro with a 15-core M5 Pro chip and 24GB RAM. For the sake of shorter computation times, we allowed for an optimality gap of $3\%$. We emphasize that this does not affect the robustness guarantees.

\begin{figure}
    \centering
    \includegraphics[width=\linewidth]{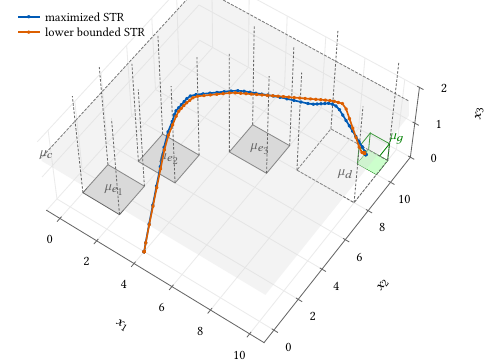}
    \caption{Spatiotemporally robust trajectories for the task $\varphi$.}
    \label{fig:3D-trajectories}
\end{figure}

\begin{figure}
    \centering
    \includegraphics[width=0.65\linewidth]{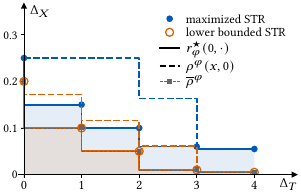}
    \caption{Spatiotemporal robustness guaranteed by the motion planner with the relaxed encoding (solid lines) and the true STR robust semantics of the planned trajectories (dashed lines).}
    \label{fig:experiment-pareto}
\end{figure}

The planned trajectories are plotted in Figure~\ref{fig:3D-trajectories}. One of them is obtained by maximizing the robustness metric, that is, with $-f^\star$ in the objective function as in \eqref{eq:planning-tradeoff1}, whereas for the other, STR is only lower bounded by $\overline{\rho}^\varphi$. Figure~\ref{fig:experiment-pareto} shows the corresponding STR Pareto curves guaranteed by the planner, as well as the true STR robust semantics $\rho^\varphi(x, 0)$ of the planned trajectories, computed post hoc. Observe, in particular, that when the scalar robustness metric \eqref{eq:scalarization-1} is maximized, the planner with the relaxed encoding guarantees the Pareto curve with the same shape as $\overline{\rho}^\varphi$ and the largest possible offset in the $\Delta_X$ direction.

The solve times, as well as the number of decision variables and constraints in these experiments are reported in Table~\ref{tab:solve-times}, where tests with smaller $\Delta_T^\textrm{max}$, increased permissible optimality gap, as well as simpler specifications are also included for reference. Observe that imposing a lower bound on STR is significantly cheaper than maximizing it. The difference, however, is much smaller if we allow for a larger optimality gap.

Lastly, we note that using the exact encoding in the planning problem led to 8485 binary variables and a 150-fold increase in solve time already for $\varphi_\textrm{cruise}$ in our experiments, despite an efficient implementation that enumerates delays only in the coordinates that are relevant for each predicate. This underscores the importance of the relaxed encoding.

\section{Conclusion}

We introduced the spatiotemporally robust motion planning problem, in which we aim to maximize, or suitably lower bound, the STR of an LTI system with respect to an STL task. To solve this problem, we constructed a MILP encoding of the STR robust semantics, turning the computation of STR into a principled optimization problem. Combining this encoding with the system dynamics allowed us to synthesize state and input trajectories with guaranteed, or maximal, spatiotemporal robustness, thereby solving the spatiotemporally robust motion planning problem. We demonstrated the method on a drone delivery task.

As in the case of MILP-based methods for spatial and temporal robustness, the main limitation of the approach is its computational complexity. Future work will therefore focus on improving computational efficiency. While the extension to linear time-varying dynamics and polyhedral input constraints is immediate, we also aim to extend the method to a wider class of systems.

\begin{acks}
Funded by the European Union (ERC, SPAROTICS, 101301781). Views and opinions expressed are however those of the authors only and do not necessarily reflect those of the European Union or the European Research Council. Neither the European Union nor the granting authority can be held responsible for them.
\end{acks}

\bibliographystyle{ACM-Reference-Format}
\bibliography{references}


\begin{thebibliography}{25}


\ifx \showCODEN    \undefined \def \showCODEN     #1{\unskip}     \fi
\ifx \showISBNx    \undefined \def \showISBNx     #1{\unskip}     \fi
\ifx \showISBNxiii \undefined \def \showISBNxiii  #1{\unskip}     \fi
\ifx \showISSN     \undefined \def \showISSN      #1{\unskip}     \fi
\ifx \showLCCN     \undefined \def \showLCCN      #1{\unskip}     \fi
\ifx \shownote     \undefined \def \shownote      #1{#1}          \fi
\ifx \showarticletitle \undefined \def \showarticletitle #1{#1}   \fi
\ifx \showURL      \undefined \def \showURL       {\relax}        \fi
\providecommand\bibfield[2]{#2}
\providecommand\bibinfo[2]{#2}
\providecommand\natexlab[1]{#1}
\providecommand\showeprint[2][]{arXiv:#2}

\bibitem[Alur et~al\mbox{.}(1996)]%
        {alur1996punctuality}
\bibfield{author}{\bibinfo{person}{Rajeev Alur}, \bibinfo{person}{Tom{\'a}s Feder}, {and} \bibinfo{person}{Thomas~A. Henzinger}.} \bibinfo{year}{1996}\natexlab{}.
\newblock \showarticletitle{The benefits of relaxing punctuality}.
\newblock \bibinfo{journal}{\emph{J. ACM}} \bibinfo{volume}{43}, \bibinfo{number}{1} (\bibinfo{date}{Jan.} \bibinfo{year}{1996}), \bibinfo{pages}{116–146}.
\newblock
\showISSN{0004-5411}
\href{https://doi.org/10.1145/227595.227602}{doi:\nolinkurl{10.1145/227595.227602}}


\bibitem[Belta and Sadraddini(2019)]%
        {belta2019formal}
\bibfield{author}{\bibinfo{person}{Calin Belta} {and} \bibinfo{person}{Sadra Sadraddini}.} \bibinfo{year}{2019}\natexlab{}.
\newblock \showarticletitle{Formal methods for control synthesis: An optimization perspective}.
\newblock \bibinfo{journal}{\emph{Annual Review of Control, Robotics, and Autonomous Systems}} \bibinfo{volume}{2}, \bibinfo{number}{1} (\bibinfo{year}{2019}), \bibinfo{pages}{115--140}.
\newblock


\bibitem[Bemporad and Morari(2007)]%
        {bemporad2007robust}
\bibfield{author}{\bibinfo{person}{Alberto Bemporad} {and} \bibinfo{person}{Manfred Morari}.} \bibinfo{year}{2007}\natexlab{}.
\newblock \showarticletitle{Robust model predictive control: A survey}.
\newblock In \bibinfo{booktitle}{\emph{Robustness in identification and control}}. \bibinfo{publisher}{Springer}, \bibinfo{pages}{207--226}.
\newblock


\bibitem[Bernat et~al\mbox{.}(2001)]%
        {bernat2001weakly}
\bibfield{author}{\bibinfo{person}{Guillem Bernat}, \bibinfo{person}{Alan Burns}, {and} \bibinfo{person}{Albert Liamosi}.} \bibinfo{year}{2001}\natexlab{}.
\newblock \showarticletitle{Weakly hard real-time systems}.
\newblock \bibinfo{journal}{\emph{IEEE Trans. Comput.}} \bibinfo{volume}{50}, \bibinfo{number}{4} (\bibinfo{year}{2001}), \bibinfo{pages}{308--321}.
\newblock


\bibitem[Chen et~al\mbox{.}(2022)]%
        {chen2022stl}
\bibfield{author}{\bibinfo{person}{Hongkai Chen}, \bibinfo{person}{Shan Lin}, \bibinfo{person}{Scott~A Smolka}, {and} \bibinfo{person}{Nicola Paoletti}.} \bibinfo{year}{2022}\natexlab{}.
\newblock \showarticletitle{An STL-based formulation of resilience in cyber-physical systems}. In \bibinfo{booktitle}{\emph{International Conference on Formal Modeling and Analysis of Timed Systems}}. Springer, \bibinfo{pages}{117--135}.
\newblock


\bibitem[Diamond and Boyd(2016)]%
        {diamond2016cvxpy}
\bibfield{author}{\bibinfo{person}{Steven Diamond} {and} \bibinfo{person}{Stephen Boyd}.} \bibinfo{year}{2016}\natexlab{}.
\newblock \showarticletitle{{CVXPY}: {A} {P}ython-embedded modeling language for convex optimization}.
\newblock \bibinfo{journal}{\emph{Journal of Machine Learning Research}} \bibinfo{volume}{17}, \bibinfo{number}{83} (\bibinfo{year}{2016}), \bibinfo{pages}{1--5}.
\newblock


\bibitem[Dokhanchi et~al\mbox{.}(2014)]%
        {dokhanchi2014line}
\bibfield{author}{\bibinfo{person}{Adel Dokhanchi}, \bibinfo{person}{Bardh Hoxha}, {and} \bibinfo{person}{Georgios Fainekos}.} \bibinfo{year}{2014}\natexlab{}.
\newblock \showarticletitle{On-line monitoring for temporal logic robustness}. In \bibinfo{booktitle}{\emph{International Conference on Runtime Verification}}. Springer, \bibinfo{pages}{231--246}.
\newblock


\bibitem[Donzé and Maler(2010)]%
        {donze_robust_2010}
\bibfield{author}{\bibinfo{person}{Alexandre Donzé} {and} \bibinfo{person}{Oded Maler}.} \bibinfo{year}{2010}\natexlab{}.
\newblock \showarticletitle{Robust {Satisfaction} of {Temporal} {Logic} over {Real}-{Valued} {Signals}}.
\newblock In \bibinfo{booktitle}{\emph{Formal {Modeling} and {Analysis} of {Timed} {Systems}}}. Vol.~\bibinfo{volume}{6246}. \bibinfo{publisher}{Springer Berlin Heidelberg}, \bibinfo{address}{Berlin, Heidelberg}, \bibinfo{pages}{92--106}.
\newblock
\showISBNx{978-3-642-15296-2 978-3-642-15297-9}


\bibitem[Fainekos and Pappas(2009)]%
        {fainekos_robustness_2009}
\bibfield{author}{\bibinfo{person}{Georgios~E. Fainekos} {and} \bibinfo{person}{George~J. Pappas}.} \bibinfo{year}{2009}\natexlab{}.
\newblock \showarticletitle{Robustness of temporal logic specifications for continuous-time signals}.
\newblock \bibinfo{journal}{\emph{Theoretical Computer Science}} \bibinfo{volume}{410}, \bibinfo{number}{42} (\bibinfo{date}{Sept.} \bibinfo{year}{2009}), \bibinfo{pages}{4262--4291}.
\newblock
\showISSN{03043975}


\bibitem[Farahani et~al\mbox{.}(2015)]%
        {farahani2015robust}
\bibfield{author}{\bibinfo{person}{Samira~S Farahani}, \bibinfo{person}{Vasumathi Raman}, {and} \bibinfo{person}{Richard~M Murray}.} \bibinfo{year}{2015}\natexlab{}.
\newblock \showarticletitle{Robust model predictive control for signal temporal logic synthesis}.
\newblock \bibinfo{journal}{\emph{IFAC-PapersOnLine}} \bibinfo{volume}{48}, \bibinfo{number}{27} (\bibinfo{year}{2015}), \bibinfo{pages}{323--328}.
\newblock


\bibitem[Freeman and Kokotovic(2008)]%
        {freeman2008robust}
\bibfield{author}{\bibinfo{person}{Randy Freeman} {and} \bibinfo{person}{Petar~V Kokotovic}.} \bibinfo{year}{2008}\natexlab{}.
\newblock \bibinfo{booktitle}{\emph{Robust nonlinear control design: state-space and Lyapunov techniques}}.
\newblock \bibinfo{publisher}{Springer Science \& Business Media}.
\newblock


\bibitem[{Gurobi Optimization, LLC}(2026)]%
        {gurobi}
\bibfield{author}{\bibinfo{person}{{Gurobi Optimization, LLC}}.} \bibinfo{year}{2026}\natexlab{}.
\newblock \bibinfo{title}{{Gurobi Optimizer Reference Manual}}.
\newblock
\urldef\tempurl%
\url{https://www.gurobi.com}
\showURL{%
\tempurl}


\bibitem[Karp(1972)]%
        {karp1972reducibility}
\bibfield{author}{\bibinfo{person}{Richard~M Karp}.} \bibinfo{year}{1972}\natexlab{}.
\newblock \showarticletitle{Reducibility among combinatorial problems}. In \bibinfo{booktitle}{\emph{Complexity of Computer Computations: Proceedings of a symposium on the Complexity of Computer Computations}}. Springer, \bibinfo{address}{Yorktown Heights, NY}, \bibinfo{pages}{85--103}.
\newblock


\bibitem[Kurtz and Lin(2022)]%
        {kurtz_mixed-integer_2022}
\bibfield{author}{\bibinfo{person}{Vincent Kurtz} {and} \bibinfo{person}{Hai Lin}.} \bibinfo{year}{2022}\natexlab{}.
\newblock \showarticletitle{Mixed-{Integer} {Programming} for {Signal} {Temporal} {Logic} {With} {Fewer} {Binary} {Variables}}.
\newblock \bibinfo{journal}{\emph{IEEE Control Systems Letters}}  \bibinfo{volume}{6} (\bibinfo{year}{2022}), \bibinfo{pages}{2635--2640}.
\newblock
\showISSN{2475-1456}
\href{https://doi.org/10.1109/LCSYS.2022.3172857}{doi:\nolinkurl{10.1109/LCSYS.2022.3172857}}


\bibitem[Le et~al\mbox{.}(2024)]%
        {le2024time}
\bibfield{author}{\bibinfo{person}{Nhan-Khanh Le}, \bibinfo{person}{Erfaun Noorani}, \bibinfo{person}{Sandra Hirche}, {and} \bibinfo{person}{John~S Baras}.} \bibinfo{year}{2024}\natexlab{}.
\newblock \showarticletitle{Time-robust path planning with piece-wise linear trajectory for signal temporal logic specifications}. In \bibinfo{booktitle}{\emph{2024 American Control Conference (ACC)}}. IEEE, \bibinfo{pages}{4133--4140}.
\newblock


\bibitem[Lenstra~Jr(1983)]%
        {lenstra1983integer}
\bibfield{author}{\bibinfo{person}{Hendrik~W Lenstra~Jr}.} \bibinfo{year}{1983}\natexlab{}.
\newblock \showarticletitle{Integer programming with a fixed number of variables}.
\newblock \bibinfo{journal}{\emph{Mathematics of operations research}} \bibinfo{volume}{8}, \bibinfo{number}{4} (\bibinfo{year}{1983}), \bibinfo{pages}{538--548}.
\newblock


\bibitem[Lindemann and Dimarogonas(2018)]%
        {lindemann2018control}
\bibfield{author}{\bibinfo{person}{Lars Lindemann} {and} \bibinfo{person}{Dimos~V Dimarogonas}.} \bibinfo{year}{2018}\natexlab{}.
\newblock \showarticletitle{Control barrier functions for signal temporal logic tasks}.
\newblock \bibinfo{journal}{\emph{IEEE control systems letters}} \bibinfo{volume}{3}, \bibinfo{number}{1} (\bibinfo{year}{2018}), \bibinfo{pages}{96--101}.
\newblock


\bibitem[Lindemann et~al\mbox{.}(2022)]%
        {lindemann_temporal_2022}
\bibfield{author}{\bibinfo{person}{Lars Lindemann}, \bibinfo{person}{Alena Rodionova}, {and} \bibinfo{person}{George Pappas}.} \bibinfo{year}{2022}\natexlab{}.
\newblock \showarticletitle{Temporal {Robustness} of {Stochastic} {Signals}}. In \bibinfo{booktitle}{\emph{25th {ACM} {International} {Conference} on {Hybrid} {Systems}: {Computation} and {Control}}}. \bibinfo{publisher}{ACM}, \bibinfo{address}{Milan, Italy}, \bibinfo{pages}{1--11}.
\newblock
\showISBNx{978-1-4503-9196-2}


\bibitem[Maggio et~al\mbox{.}(2020)]%
        {maggio2020control}
\bibfield{author}{\bibinfo{person}{Martina Maggio}, \bibinfo{person}{Arne Hamann}, \bibinfo{person}{Eckart Mayer-John}, {and} \bibinfo{person}{Dirk Ziegenbein}.} \bibinfo{year}{2020}\natexlab{}.
\newblock \showarticletitle{Control-system stability under consecutive deadline misses constraints}. In \bibinfo{booktitle}{\emph{32nd Euromicro Conference on Real-Time Systems (ECRTS 2020)}}. Schloss Dagstuhl--Leibniz-Zentrum f{\"u}r Informatik, \bibinfo{pages}{21--1}.
\newblock


\bibitem[Maler and Nickovic(2004)]%
        {maler2004monitoring}
\bibfield{author}{\bibinfo{person}{Oded Maler} {and} \bibinfo{person}{Dejan Nickovic}.} \bibinfo{year}{2004}\natexlab{}.
\newblock \showarticletitle{Monitoring temporal properties of continuous signals}. In \bibinfo{booktitle}{\emph{International symposium on formal techniques in real-time and fault-tolerant systems}}. Springer, \bibinfo{pages}{152--166}.
\newblock


\bibitem[Raman et~al\mbox{.}(2014)]%
        {raman_model_2014}
\bibfield{author}{\bibinfo{person}{Vasumathi Raman}, \bibinfo{person}{Alexandre Donze}, \bibinfo{person}{Mehdi Maasoumy}, \bibinfo{person}{Richard~M. Murray}, \bibinfo{person}{Alberto Sangiovanni-Vincentelli}, {and} \bibinfo{person}{Sanjit~A. Seshia}.} \bibinfo{year}{2014}\natexlab{}.
\newblock \showarticletitle{Model predictive control with signal temporal logic specifications}. In \bibinfo{booktitle}{\emph{53rd {IEEE} {Conference} on {Decision} and {Control}}}. \bibinfo{publisher}{IEEE}, \bibinfo{address}{Los Angeles, CA, USA}, \bibinfo{pages}{81--87}.
\newblock
\showISBNx{978-1-4673-6090-6 978-1-4799-7746-8 978-1-4799-7745-1}
\href{https://doi.org/10.1109/CDC.2014.7039363}{doi:\nolinkurl{10.1109/CDC.2014.7039363}}


\bibitem[Rodionova et~al\mbox{.}(2021)]%
        {rodionova_time-robust_2021}
\bibfield{author}{\bibinfo{person}{Alena Rodionova}, \bibinfo{person}{Lars Lindemann}, \bibinfo{person}{Manfred Morari}, {and} \bibinfo{person}{George~J. Pappas}.} \bibinfo{year}{2021}\natexlab{}.
\newblock \showarticletitle{Time-{Robust} {Control} for {STL} {Specifications}}. In \bibinfo{booktitle}{\emph{2021 60th {IEEE} {Conference} on {Decision} and {Control} ({CDC})}}. \bibinfo{publisher}{IEEE}, \bibinfo{address}{Austin, TX, USA}, \bibinfo{pages}{572--579}.
\newblock
\showISBNx{978-1-6654-3659-5}


\bibitem[Sadraddini and Belta(2015)]%
        {sadraddini2015robust}
\bibfield{author}{\bibinfo{person}{Sadra Sadraddini} {and} \bibinfo{person}{Calin Belta}.} \bibinfo{year}{2015}\natexlab{}.
\newblock \showarticletitle{Robust temporal logic model predictive control}. In \bibinfo{booktitle}{\emph{2015 53rd Annual Allerton Conference on Communication, Control, and Computing (Allerton)}}. IEEE, \bibinfo{pages}{772--779}.
\newblock


\bibitem[Sch{\"o}n and Lindemann(2026)]%
        {schon_spatiotemporal_2026}
\bibfield{author}{\bibinfo{person}{Oliver Sch{\"o}n} {and} \bibinfo{person}{Lars Lindemann}.} \bibinfo{year}{2026}\natexlab{}.
\newblock \showarticletitle{Spatiotemporal Robustness of Temporal Logic Tasks Using Multi-Objective Reasoning}. In \bibinfo{booktitle}{\emph{Computer Aided Verification}}. \bibinfo{publisher}{Springer Nature Switzerland}, \bibinfo{address}{Cham}, \bibinfo{pages}{432--456}.
\newblock
\showISBNx{978-3-032-32537-2}


\bibitem[Sinnema and Maggio(2025)]%
        {sinnema2025analysis}
\bibfield{author}{\bibinfo{person}{Yde Sinnema} {and} \bibinfo{person}{Martina Maggio}.} \bibinfo{year}{2025}\natexlab{}.
\newblock \showarticletitle{Analysis of control systems under sensor timing misalignments}. In \bibinfo{booktitle}{\emph{2025 IEEE 31st Real-Time and Embedded Technology and Applications Symposium (RTAS)}}. IEEE, \bibinfo{pages}{137--150}.
\newblock


\end{thebibliography}

\appendix

\section{The Big-$M$-Method}\label{app:big-M}

\begin{lemma}[Big-$M$ minimum]\label{lem:big-M-min}
    Let $c_1, c_2, \dots, c_m\in\mathbb{R}$ and $M\geq 0$. Every feasible point $(d, q)\in\mathbb{R}\times\{0, 1\}^m$ of
    \begin{subequations}\label{eq:min-selection}
        \begin{align}
        & \sum_{i=1}^m q_i = 1, \label{eq:big-M-min-select} \\
        & d\leq c_i, \label{eq:big-M-min-ineq} \\
        & d\geq c_i - (1-q_i)M, \label{eq:big-M-min-eq}
        \end{align}
    \end{subequations}
    $i = 1, 2, \dots, m$, satisfies $d = \min_{i\in[1;m]} c_i$. Moreover, \eqref{eq:min-selection} is feasible if and only if 
    \begin{equation*}
        M\geq\max_{i\in[1;m]} c_i - \min_{i\in[1;m]} c_i.
    \end{equation*}
\end{lemma}
\begin{proof}
    Assume $(d, q)$ is feasible, and let $j$ be the unique index with $q_j = 1$. The constraints for $i = j$ give $d = c_j$, and $d\leq c_i$ for all $i$ then yields $d = \min_{i\in[1;m]} c_i$.
    
    The constraints for $i\neq j$ require $c_i - M\leq\min_{l\in[1;m]} c_l$, so $M\geq\max_{i\in[1;m]} c_i - \min_{i\in[1;m]} c_i$ is necessary. Conversely, if this inequality holds, then $q_j = 1$ for some $j$ with $c_j = \min_{i\in[1;m]} c_i$, $q_i = 0$ for $i\neq j$, and $d = \min_{i\in[1;m]} c_i$ define a feasible point.
\end{proof}

The same result holds for the maximum, after changing the inequalities \eqref{eq:big-M-min-ineq} and \eqref{eq:big-M-min-eq} to $d\geq c_i$ and $d\leq c_i + (1-q_i)M$, respectively.

\section{Details of the MILP Encoding}\label{app:naive-MILP-details}
Here, we present the details of the exact MILP encoding of the STR robust semantics from Section~\ref{sec:MILP-naive}, that is, the application of the big-$M$-method to each extremum derived in that section. Additionally, we indicate which variables and constraints are kept in the relaxed encoding from Section~\ref{sec:relaxation}. For the sake of readability, we suppress the dependence on $\Delta_T$ and write out the encoding for a fixed $\Delta_T\in[0; \Delta_T^\textrm{max}]$.

\subsection*{Conjunction}
Exact encoding:
\begin{subequations}
    \begin{align}
        & r_\varphi^\star(t) \in \mathbb{R}, \label{eq:and-s}\\
        & w_{\varphi'}(t), w_{\varphi''}(t) \in \{0, 1\},\\
        & w_{\varphi'}(t) + w_{\varphi''}(t) = 1,\\
        & r_\varphi^\star(t) \leq r_{\varphi'}^\star(t), \label{eq:and-bound1}\\
        & r_\varphi^\star(t) \leq r_{\varphi''}^\star(t), \label{eq:and-bound2}\\
        & r_\varphi^\star(t) \geq r_{\varphi'}^\star(t) - (1-w_{\varphi'}(t))M,\\
        & r_\varphi^\star(t) \geq r_{\varphi''}^\star(t) - (1-w_{\varphi''}(t))M.
    \end{align}
\end{subequations}
Relaxed encoding: \eqref{eq:and-s}, \eqref{eq:and-bound1}, and \eqref{eq:and-bound2}.

\subsection*{Disjunction}
Exact encoding:
\begin{subequations}\label{eq:MILP-disjunction}
    \begin{align}
        & r_\varphi^\star(t) \in \mathbb{R}, \label{eq:or-s}\\
        & w_{\varphi'}(t), w_{\varphi''}(t) \in \{0, 1\},\\
        & w_{\varphi'}(t) + w_{\varphi''}(t) = 1,\\ 
        & r_\varphi^\star(t) \geq r_{\varphi'}^\star(t),\\
        & r_\varphi^\star(t) \geq r_{\varphi''}^\star(t),\\
        & r_\varphi^\star(t) \leq r_{\varphi'}^\star(t) + (1-w_{\varphi'}(t)) M,\\
        & r_\varphi^\star(t) \leq r_{\varphi''}^\star(t) + (1-w_{\varphi''}(t)) M. \label{eq:or-last}
    \end{align}
\end{subequations}
Relaxed encoding: \eqref{eq:or-s}--\eqref{eq:or-last}.

\subsection*{Always}
Exact encoding:
\begin{subequations}
    \begin{align}
        & r_\varphi^\star(t) \in \mathbb{R}, \label{eq:always-s}\\
        & w_\varphi (\tau) \in \{0,1\}, && \tau \in t\oplus[a; b],\\
        & \sum_{\tau \in t\oplus[a; b]} w_\varphi(\tau) = 1,\\
        & r_\varphi^\star(t) \leq r_{\varphi'}^\star(\tau)  && \forall \tau \in t\oplus[a; b], \label{eq:always-bound}\\
        & r_\varphi^\star(t) \geq r_{\varphi'}^\star (\tau) - (1-w_\varphi(\tau))M, && \forall \tau \in t\oplus[a; b].
    \end{align}
\end{subequations}
Relaxed encoding: \eqref{eq:always-s} and \eqref{eq:always-bound}.

\subsection*{Eventually}
Exact encoding:
\begin{subequations}\label{eq:eventually-MILP}
    \begin{align}
        & r_\varphi^\star(t) \in \mathbb{R}, \label{eq:eventually-s}\\
        & w_\varphi (\tau) \in \{0,1\}, \quad \quad \tau \in t\oplus[a; b],\\
        & \sum_{\tau \in t\oplus[a; b]} w_\varphi(\tau) = 1,\\
        & r_\varphi^\star(t) \geq r_{\varphi'}^\star(\tau)  \quad \quad \forall \tau \in t\oplus[a; b],\\
        & r_\varphi^\star(t) \leq r_{\varphi'}^\star(\tau) + (1-w_\varphi(\tau)) M, \quad \quad \forall \tau \in t\oplus[a; b]. \label{eq:eventually-last}
    \end{align}
\end{subequations}
Relaxed encoding: \eqref{eq:eventually-s}--\eqref{eq:eventually-last}.

\subsection*{Until}
Exact encoding:
\begin{subequations}\label{eq:MILP-until-efficient}
    \begin{align}
        & z_{\varphi'}^\star (\tau) \in \mathbb{R}, && \tau \in t\oplus [a;b], \label{eq:until-z1}\\
        & u_{\varphi'}^r(\tau) \in \{0, 1\}, && \tau \in [t; t+b],\\
        & u_{\varphi'}^z(\tau) \in \{0, 1\}, && \tau \in t\oplus [a+1;b],\\
        & z_{\varphi', \varphi''}^\star (\tau) \in \mathbb{R}, && \tau \in t\oplus [a;b], \label{eq:until-zboth}\\
        & v_{\varphi'}(\tau) \in \{0, 1\}, && \tau \in t\oplus [a;b],\\
        & v_{\varphi''}(\tau) \in \{0, 1\}, && \tau \in t\oplus [a;b],\\
        & r_\varphi^\star(t) \in \mathbb{R}, \label{eq:until-s}\\
        & w_\varphi (\tau) \in \{0,1\}, && \tau \in t\oplus[a; b], \label{eq:until-w}\\
        & \sum_{\tau\in [t; t+a]} u_{\varphi'}^r(\tau) = 1,\\
        & u_{\varphi'}^z(\tau) + u_{\varphi'}^r(\tau) = 1 && \forall \tau \in t\oplus [a+1;b],\\
        & v_{\varphi'}(\tau) + v_{\varphi''}(\tau) = 1 && \forall \tau \in t\oplus [a;b],\\
        & \sum_{\tau \in t\oplus[a; b]} w_\varphi(\tau) = 1, \label{eq:until-w-sum}\\
        & z_{\varphi'}^\star (t+a) \leq r_{\varphi'}^\star(\tau) && \forall \tau\in [t; t+a], \label{eq:until-bound1}\\
        & z_{\varphi'}^\star (\tau) \leq z_{\varphi'}^\star (\tau-1) && \forall \tau \in t\oplus [a+1;b], \label{eq:until-bound2}\\
        & z_{\varphi'}^\star (\tau) \leq r_{\varphi'}^\star (\tau) && \forall \tau \in t\oplus [a+1;b], \label{eq:until-bound3}\\
        & z_{\varphi', \varphi''}^\star (\tau) \leq z_{\varphi'}^\star(\tau)  && \forall \tau \in t\oplus [a;b], \label{eq:until-bound4}\\
        & z_{\varphi', \varphi''}^\star (\tau) \leq r_{\varphi''}^\star(\tau)  && \forall \tau \in t\oplus [a;b], \label{eq:until-bound5}\\
        & r_\varphi^\star(t) \geq z_{\varphi', \varphi''}^\star (\tau) && \forall \tau \in t\oplus [a;b], \label{eq:until-bound6}\\
        & z_{\varphi'}^\star (t+a) \geq r_{\varphi'}^\star(\tau) - (1-u_{\varphi'}^r(\tau))M && \forall \tau\in [t; t+a],\\
        & z_{\varphi'}^\star (\tau) \geq z_{\varphi'}^\star(\tau-1) - (1-u_{\varphi'}^z(\tau))M && \forall \tau \in t\oplus [a+1;b],\\
        & z_{\varphi'}^\star (\tau) \geq r_{\varphi'}^\star(\tau) - (1-u_{\varphi'}^r(\tau))M && \forall \tau \in t\oplus [a+1;b],\\
        & z_{\varphi', \varphi''}^\star (\tau) \geq z_{\varphi'}^\star(\tau) - (1-v_{\varphi'}(\tau))M && \forall \tau \in t\oplus [a;b],\\
        & z_{\varphi', \varphi''}^\star (\tau) \geq r_{\varphi''}^\star(\tau) - (1-v_{\varphi''}(\tau))M && \forall \tau \in t\oplus [a;b],\\
        & r_\varphi^\star(t) \leq z_{\varphi', \varphi''}^\star (\tau) + (1-w_\varphi(\tau))M && \forall \tau \in t\oplus [a;b]. \label{eq:until-s-max}
    \end{align}
\end{subequations}
Here, $u_{\varphi'}^r(\tau)=1$ if and only if $r_{\varphi'}^\star(\tau)$ is selected as the running minimum $z_{\varphi'}^\star(\max\{\tau,\, t+a\})$, while $u_{\varphi'}^z(\tau)=1$ if and only if the running minimum is carried over from $z_{\varphi'}^\star(\tau-1)$. Similarly, $v_{\varphi'}(\tau)=1$ if and only if the running minimum $z_{\varphi'}^\star(\tau)$ is selected as $z_{\varphi', \varphi''}^\star(\tau)$, while $v_{\varphi''}(\tau)=1$ if and only if $r_{\varphi''}^\star(\tau)$ is selected as $z_{\varphi', \varphi''}^\star(\tau)$.

Relaxed encoding: \eqref{eq:until-z1}, \eqref{eq:until-zboth}, \eqref{eq:until-s}, \eqref{eq:until-w}, \eqref{eq:until-w-sum}--\eqref{eq:until-bound6}, and \eqref{eq:until-s-max}.

\section{Proof of $\mathcal{P}(e)_\downarrow = \mathcal{H}(e)$}\label{app:pareto}
Using the setup of Section~\ref{sec:encoding-exactness}, we have the following result.
\begin{lemma}
    Let $e\in\mathcal{E}$. Then, we have that $\mathcal{P}(e)_\downarrow = \mathcal{H}(e)$. Hence, for every $\Delta_T\in\ennZ$,
        \begin{equation*}
            \{\Delta_X \mid (\Delta_X, \Delta_T)\in\mathcal{P}(e)_\downarrow\} = \begin{cases}
                [0, e(\Delta_T)] & \textrm{if}\quad e(\Delta_T)\geq 0,\\
                \emptyset & \textrm{if}\quad e(\Delta_T)<0.
            \end{cases}
        \end{equation*}
\end{lemma}
\begin{proof}
    Since the extended $e$ is nonincreasing, $\mathcal{H}(e)$ is downward closed, that is, $\mathcal{H}(e) = \mathcal{H}(e)_\downarrow$. Indeed, if $(\Delta_X, \Delta_T)\in\mathcal{H}(e)$ and $(\Delta_X, \Delta_T)\succcurlyeq(\Delta_X', \Delta_T')$, then $\Delta_X'\leq\Delta_X\leq e(\Delta_T)\leq e(\Delta_T')$, which implies $(\Delta_X', \Delta_T')\in \mathcal{H}(e)$ and hence $\mathcal{H}(e)_\downarrow \subseteq \mathcal{H}(e)$. The converse inclusion is trivial.

    It follows that 
    \begin{equation}
        \mathcal{P}(e)_\downarrow = (\max \mathcal{H}(e))_\downarrow \subseteq\mathcal{H}(e)_\downarrow = \mathcal{H}(e),
    \end{equation}
    using $\mathcal{H}(e)_\downarrow = (\max \mathcal{H}(e))_\downarrow \cup (\mathcal{H}(e) \backslash \max \mathcal{H}(e))_\downarrow$ by \eqref{eq:downward-closure-properties}.
    
    For the converse inclusion, let $(\Delta_X, \Delta_T)\in\mathcal{H}(e)$ and $c := e(\Delta_T)\geq\Delta_X\geq 0$. Set 
    \begin{equation}
        K := \{k\in\ennZ\mid k\geq\Delta_T,\ e(k)=c\},
    \end{equation}
    so that it is the subset of $\ennZ$ on which $e$ is equal to $e(\Delta_T)$. If $\infty\in K$, let $k^\star := \infty$. Otherwise, $e(\infty)<c$, meaning that there exists $k\in\mathbb{Z}_{\geq 0}$ with $e(k)<c$. As $e$ is nonincreasing, $K$ is then finite, and we let $k^\star := \max K$. In both cases, $\eta := (c, k^\star)\in\mathcal{H}(e)$ and $\eta\succcurlyeq(\Delta_X, \Delta_T)$.
    
    Moreover, $\eta\in\max\mathcal{H}(e)$. To see this, let $(\Delta_X', \Delta_T')\in\mathcal{H}(e)$ with $(\Delta_X', \Delta_T')\succcurlyeq\eta$. If $\Delta_T'>k^\star$, then $\Delta_T'\notin K$, so $e(\Delta_T')<c$ by monotonicity, and $c\leq\Delta_X'\leq e(\Delta_T')<c$ is a contradiction. Thus, $\Delta_T'=k^\star$, and $c\leq\Delta_X'\leq e(k^\star)=c$ shows that $(\Delta_X', \Delta_T')=\eta$. Consequently, $\mathcal{H}(e)\subseteq\mathcal{P}(e)_\downarrow$, which completes the proof of $\mathcal{P}(e)_\downarrow=\mathcal{H}(e)$. The characterization of the sections of $\mathcal{P}(e)_\downarrow$ now follows from \eqref{eq:hypo-front}.
    \end{proof}

    \section{Complexity Proofs}\label{app:complexity-proofs}
    \begin{proof}[Proof of Theorem~\ref{thm:complexity}]
Let $\mu_i$, $i=1,2,\dots, N$, denote the predicates appearing in $\varphi$ and $m_i$ the number of half-spaces defining the corresponding polyhedra $O^{\mu_i}$. The encoding of the signed distances \eqref{eq:sd-encoding} uses the binary variables $q_{\mu_i}^j(t,\delta_T)$ for $j=1,2,\dots, m_i$, $\delta_T\in[-\Delta_T^\textrm{max}; \Delta_T^\textrm{max}]^n$, and all times $t\in[0; H_\varphi]$ that are required by the temporal operators in $\varphi$ over $\mu_i$. To count all such variables, note that $q_{\mu_i}^j(t, \delta_T) = q_{\mu_i}^j(t', \delta_T')$ whenever $t\ones_n - \delta_T = t'\ones_n - \delta_T'$, since in that case, by definition, $\sigma(x, \delta_T)(t)=\sigma(x, \delta_T')(t')$ for any signal $x$. In these cases, the redundant variables are eliminated. Then, for fixed $i$ and $j$, the number of variables $q_{\mu_i}^j(t,\delta_T)$ in the worst case where $t$ runs from $0$ to $H_\varphi$ is
    \begin{align}
        \MoveEqLeft \lvert \{t \ones_n - \delta_T \in \mathbb{Z}^n \mid 0 \leq t \leq H_\varphi, \hspace{0.5em} \delta_T\in[-\Delta_T^\textrm{max}; \Delta_T^\textrm{max}]^n\}\rvert \nonumber\\
        &= \lvert C_0 \cup C_1 \cup \cdots \cup C_{H_\varphi} \rvert,
    \end{align}
    where $C_t := t\ones_n \oplus [-\Delta_T^\textrm{max}; \Delta_T^\textrm{max}]^n$. Clearly, $\lvert C_0 \rvert = (2\Delta_T^\textrm{max} + 1)^n$. Moreover, for $t\geq1$, we have $\lvert C_t \backslash C_{t-1}\rvert = (2\Delta_T^\textrm{max} + 1)^n - (2\Delta_T^\textrm{max})^n$, which implies
    \begin{equation}
        \lvert C_0 \cup C_1 \cup \cdots \cup C_{H_\varphi} \rvert = (H_\varphi+1)(2\Delta_T^\textrm{max} + 1)^n - H_\varphi (2\Delta_T^\textrm{max})^n.
    \end{equation}

    Hence, the encoding of all signed distances $d_{\mu_i}^\star (t, \delta_T)$ contributes the first term in \eqref{eq:binary-count}, where $m_\textrm{max} = \max\{m_1, m_2, \dots, m_N\}$.

    Given the signed distances, the encoding \eqref{eq:predicate-encoding} of each predicate $\mu_i$ at a given time $t$ requires no binary variables for $\Delta_T=0$ and $(2\Delta_T+1)^n-(2\Delta_T-1)^n +1$ for $\Delta_T\in[1;\Delta_T^\textrm{max}]$. Assuming again that each $\mu_i$ is needed for the entire horizon, the number of binary variables in the encoding of all predicates in $\varphi$ is at most
    \begin{align}
       \MoveEqLeft N\cdot(H_\varphi+1)\cdot \sum_{\Delta_T=1}^{\Delta_T^\textrm{max}} \big((2\Delta_T+1)^n-(2\Delta_T-1)^n +1\big) \nonumber \\
       & = N\cdot(H_\varphi+1)\cdot \bigg( \Delta_T^\textrm{max} + \sum_{k=1}^{2\Delta_T^\textrm{max}} \big( (k+1)^n - k^n \big)\bigg)\\
       & = N\cdot(H_\varphi+1)\cdot \big( \Delta_T^\textrm{max} + (2\Delta_T^\textrm{max}+1)^n - 1 \big),
    \end{align}
    using a telescoping sum in the last step. The second term in \eqref{eq:binary-count} is precisely this.

    Each Boolean operator is encoded using two binary variables at each $\Delta_T \in [0; \Delta_T^\textrm{max}]$. Hence, each of these operators appearing in $\varphi$ contributes $2(\Delta_T^\textrm{max} + 1)$ binary variables at every evaluation time $t$.

    Similarly, for a given evaluation time $t$, an always or an eventually operator over the interval $I=[a; b]$ is encoded using $b-a+1$ binary variables for each temporal perturbation level $\Delta_T$, leading to $(b-a+1)(\Delta_T^\textrm{max} +1)$ additional binary variables, upper-bounded by $(H_\varphi+1)(\Delta_T^\textrm{max} +1)$.

    Lastly, consider the until operator over an interval $I=[a;b]$ and its encoding \eqref{eq:until-encoding}. For a given $\Delta_T\in[0; \Delta_T^\textrm{max}]$, $z_{\varphi'}^\star (t+a, \Delta_T)$ is computed using $a+1$ binary variables, and the encoding of $z_{\varphi'}^\star (\tau, \Delta_T)$ involves two for each $\tau\in t\oplus[a+1;b]$, meaning a total of $2(b-a)$. Similarly, encoding $z_{\varphi',\varphi''}^\star (\tau, \Delta_T)$ for all $\tau\in t\oplus[a;b]$ takes $2(b-a+1)$ binary variables, and the outer maximum requires further $b-a+1$. Hence, the MILP encoding of $\mathbf{U}_{[a;b]}$ introduces
    \begin{equation}
        (\Delta_T^\textrm{max} + 1)(5b - 4a + 4) \leq (\Delta_T^\textrm{max} + 1)(5H_\varphi + 4)
    \end{equation}
    binary decision variables at each evaluation time $t$.

    Every operator of $\varphi$ is evaluated at a set of times contained in $[0;H_\varphi]$, that is, each of these is instantiated at most $H_\varphi+1$ times. Multiplying the bounds derived above by the number of instances and summing over the $K_\mathrm{B}$ Boolean and $K_\mathrm{T}$ temporal operators gives the third term in \eqref{eq:binary-count}, using $(H_\varphi+1)(\Delta_T^\textrm{max} + 1) \leq (5H_\varphi+4)(\Delta_T^\textrm{max} + 1)$.

    Finally, the asymptotic bound follows from \eqref{eq:binary-count} by dropping the negative term $-H_\varphi(2\Delta_T^\textrm{max})^n$, noting that $(2\Delta_T^\textrm{max}+1)^n + \Delta_T^\textrm{max} - 1\leq 2(2\Delta_T^\textrm{max}+1)^n$ and $m_\textrm{max}\geq 1$, so that the second term is at most twice the first, and using $2K_\mathrm{B} + (5H_\varphi+4)K_\mathrm{T}\leq 5(H_\varphi+1)(K_\mathrm{B}+K_\mathrm{T})$.
\end{proof}

\begin{proof}[Proof of Theorem~\ref{thm:complexity-relaxed}]
    Binary variables remain only in the encoding of maxima, namely in the disjunction \eqref{eq:MILP-disjunction}, the eventually operator \eqref{eq:eventually-MILP}, and the outer maximum of the until operator in \eqref{eq:MILP-until-efficient}. At each evaluation time $t$ and each level $\Delta_T$, these use $2$, $b-a+1\leq H_\varphi+1$, and $b-a+1\leq H_\varphi+1$ binary variables, respectively. As in the proof of Theorem~\ref{thm:complexity}, every operator is instantiated at no more than $H_\varphi+1$ evaluation times and $\Delta_T^\textrm{max}+1$ levels, which yields \eqref{eq:binary-count-relaxed}.
\end{proof}
\end{document}